\documentclass[11pt]{article}
\usepackage{pdfpages}
\usepackage[a4paper,margin=24mm,headheight=14pt]{geometry}
\usepackage[T1]{fontenc}
\usepackage{lmodern,microtype}
\usepackage{amsmath,amssymb,amsthm,mathtools,bm}
\usepackage{booktabs,longtable,array,tabularx,multirow}
\usepackage{graphicx,float,caption,subcaption}
\usepackage{xcolor,natbib,url,enumitem,fancyhdr}
\usepackage[colorlinks=true,linkcolor=black,citecolor=black,urlcolor=teal]{hyperref}
\usepackage[nameinlink,noabbrev]{cleveref}
\definecolor{ink}{HTML}{182C38}
\definecolor{teal}{HTML}{126A73}
\definecolor{rust}{HTML}{B05236}
\setlist{nosep,leftmargin=1.5em}
\newcommand{\E}{\mathbb E}

\newcommand{\diag}{\operatorname{diag}}

\theoremstyle{definition}
\theoremstyle{remark}
\newcommand{\fig}[3]{\begin{figure}[htbp]\centering\includegraphics[width=#2\textwidth]{figures/#1.pdf}\caption{#3}\label{fig:#1}\end{figure}}

\newcommand{\FinalPaths}{2,272}
\newcommand{\FinalSessions}{72,704}
\newcommand{\PrimaryBandMean}{8.3337}
\newcommand{\PrimaryResetMean}{6.8864}
\newcommand{\PrimaryGap}{-1.4474}
\newcommand{\PrimaryLow}{-2.2133}
\newcommand{\PrimaryHigh}{-0.6791}
\newcommand{\BandQFive}{-40.8498}
\newcommand{\ResetQFive}{-31.2993}
\newcommand{\BandFactorSquare}{325.2487}
\newcommand{\ResetFactorSquare}{209.1128}

\title{\vspace{-8mm}\textbf{Cost-aware inventory control in RFQ markets}\\[4mm]}
\author{Nalin Dhiman$^{1,*}$ Kritika Thakur$^{1,*}$\\[3pt]
\small $^{1}$School of Computing and Electrical Engineering\\ Indian Institute of Technology Mandi\\ Himachal Pradesh, India\\
\small $^{*}$Correspondence: d24008@students.iitmandi.ac.in}

\date{}
\begin{document}
\maketitle\thispagestyle{empty}
\begin{abstract}
Inventory intervention links a dealer's current exposure to future quoting opportunities and trading costs. We develop a self-financing framework that treats inventory as a controlled walker and evaluates partial exchange resets through continuation values. We then isolate the contribution of the intervention rule by matching predictive information, quote-price rules, parameter packages, and admissible inventory against a conventional basis-aware band. The prospectively specified synthetic study uses an offline RFQ execution engine, equal 24-package tuning budgets, independent validation, two held-out opponent structures, and \FinalPaths{} independent price/customer paths. Across \FinalSessions{} policy executions, the primary mean PnL is \PrimaryBandMean{} for the conventional controller and \PrimaryResetMean{} for the reset controller. The paired difference is \PrimaryGap{} currency units per session, with a stratified path-bootstrap 95\% interval [\PrimaryLow{}, \PrimaryHigh{}]. The conventional controller earns more mean PnL in this comparison, while the reset controller pays lower fees, carries lower squared inventory and loading-exposure proxies, and achieves a less negative descriptive fifth PnL percentile. The analysis derives the self-financing reduction, finite-model improvement conditions, Brownian diagnostic costs, and conditional response bounds. By retaining earlier positive comparisons alongside the matched-package results, the study shows how parameter selection and exposure affect the interpretation of apparent reset gains. The resulting benchmark provides a reproducible way to distinguish intervention performance from advantages elsewhere in the trading policy.

\end{abstract}
\section{Introduction}
A dealer answering a request for quote (RFQ) chooses a price, while the customer and competing dealers determine whether the trade occurs. Each successful trade changes the dealer's cash and inventory. The dealer must then decide how much exposure to retain, how to attract offsetting customer flow, and when to trade on an exchange. External hedging releases inventory capacity but incurs execution costs. Retaining inventory saves those costs and preserves future trading opportunities, while exposing the dealer to subsequent price changes. The interaction between these choices makes inventory intervention a central part of RFQ market making. We study this decision by treating inventory as a controlled walker. Customer fills move the walker in jumps, quotes influence its transition probabilities, and exchange transactions move it towards feasible inventory targets. An intervention can be partial: the dealer reduces or redirects exposure without returning every position to zero. We call this an inventory reset. The reset is an ordinary self-financing trade, with principal and fees recorded in cash; accumulated gains and losses, elapsed time, and available information remain part of the state. Our research question is whether a continuation-value rule improves monetary performance relative to a conventional partial-target controller. A continuation rule ranks feasible interventions by their execution cost and expected subsequent value. Its appeal is that future customer flow, quoting capacity, and settlement can make the best target depend on more than current inventory. Evaluating that appeal requires a controlled comparison. Quote edge, predictive information, parameter selection, and exposure constraints all affect returns, so changing an entire policy can obscure the contribution of the intervention rule itself. We develop a self-financing control framework and an attribution benchmark that separates these effects. The primary comparison supplies both controllers with the same public information, development-selected parameter package, causal quote-price formula, and admissible inventory region. The conventional target is also available to the continuation controller. Shared primitive event histories support paired evaluation, and independent replay verifies the monetary ledger, quote decisions, and reserved capacity. Mathematical results connect accounting, finite-state dynamic programming, and conditional improvement to the assumptions required for a valid continuation comparison. The final experiment comprises 72,704 sessions on 2,272 independent synthetic paths. The conventional controller earns mean PnL of 8.3337, compared with 6.8864 for the continuation-reset controller. The paired mean difference is $-1.4474$, with a 95\% interval of $[-2.2133,-0.6791]$. The continuation controller simultaneously pays fewer fees and carries less measured exposure, with a higher empirical fifth PnL percentile. The accounting decomposition places the largest component of its lower mean PnL in price-move exposure. These results identify an economically meaningful tradeoff within common inventory constraints and show why intervention choice, realised exposure, and complete-policy performance should be examined together.

\fig{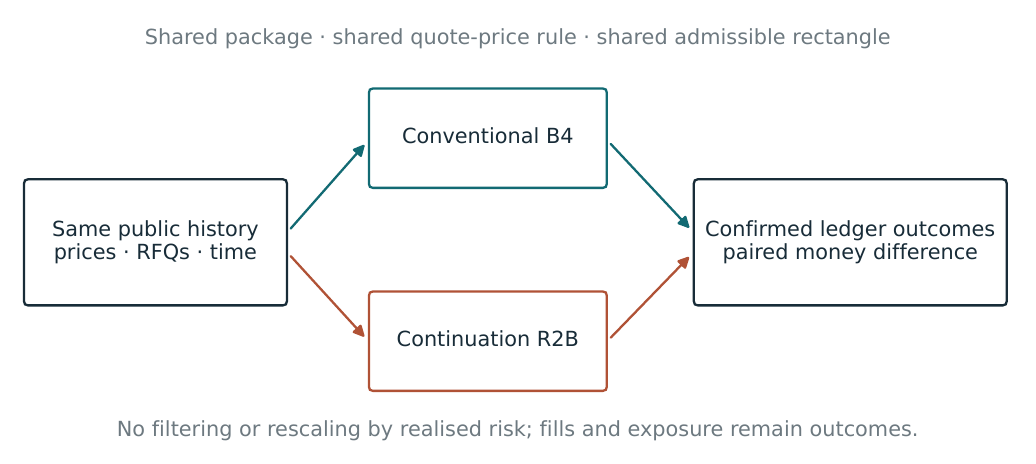}{1}{The attribution design fixes information, quote-price rules, parameter package, and admissible exposure region before final evaluation. The resulting admissions, fills, holdings, fees, and PnL measure the consequences of the controller substitution.}

\subsection{Related work}
Inventory-aware quoting is established in \citet{avellaneda2008} and \citet{gueant2013}. \citet{guilbaud2013} formulate the joint control of passive quotes and discrete market orders as a mixed regular/impulse problem. \citet{barzykin2022} develop dealer pricing with external hedging, execution costs, impact, and an internalisation region. More recent models examine competing dealers and aggregate impact \citep{boyce2026}, and the warehousing or external hedging of stochastic flow when incoming flow cannot be skewed \citep{bergault2025flow}. These studies establish the economic setting for the intervention question considered here. Continuation values depend on the information used to describe future flow. \citet{barzykin2026hawkes} condition values on RFQ history and compare approximations against an exact lifted reference using paired simulated regret. \citet{barzykin2026information} derive local quote corrections for adverse selection and information revealed by inventory skew. \citet{marin2026} analyse RFQ pricing interventions and confounding in historical data. These contributions motivate our separation of public information, quote construction, and intervention choice. Simulation assumptions also influence measured performance: \citet{lalor2026} examine the consequences of fill and adverse-selection modelling. Our benchmark specifies its price, customer, opponent, matching, and settlement laws and retains transaction costs throughout. The mathematical background spans inventory control and stochastic resetting. Brownian adjustment-cost models yield band-policy results \citep{dai2013}, while diffusion resetting and displacement costs provide cycle diagnostics \citep{evans2011,evans2020,sunil2023}. Trajectory response and nonequilibrium theory clarify the support and perturbation assumptions required by response calculations \citep{maes2020,maes2026}. High-dimensional disordered dynamics offer a further physical motivation \citep{ros2026}. Our contribution brings these perspectives into a finite-event RFQ benchmark with explicit cash accounting and a controlled intervention comparison. The methods below define the model and estimand; the results quantify the monetary and exposure tradeoff; the discussion develops its implications and limitations.

\section{Methods}
\subsection{RFQ environment and self-financing accounting}
We study a dealer that answers customer RFQs and trades on an exchange to manage inventory. The experiment has two products, twelve five-second RFQ intervals, three RFQs per interval, and a two-second final hedge window. Customer quantities are drawn from 2, 4, and 10 units. The supplied offline execution engine applies matching eligibility, ties, lot/tick rounding, fees, penalties, and settlement. Public position limits are 50 units for A and 25 for B; exchange fees are 0.01 and 0.02 per unit respectively. Both products have unit multipliers in the experiment. The supplement gives the full event contract and generator.

For the general accounting model, let physical inventory be $q_t$, cash $c_t$, public reference prices $s_t$, and positive contract multipliers $M=\diag(m_1,\ldots,m_n)$. Customer side $d_o=+1$ denotes BUY and $d_o=-1$ denotes SELL. For RFQ quantity $z_o$, quote price $p_o$, and winning-and-eligibility indicator $F_o$, the customer transaction is
\begin{equation}\label{eq:method-customer}
 \Delta q_o=-d_oz_oF_oe_{i_o},\qquad
 \Delta c_o=d_om_{i_o}z_op_oF_o.
\end{equation}
Thus a customer BUY reduces dealer inventory. An exchange trade $u$ moves the dealer to a new, possibly nonzero inventory and books its actual execution price and fee:
\begin{equation}\label{eq:method-reset}
 q'=q+u,\qquad
 c'=c-(Mu)^\top\bar p^{\rm ex}(u)-C_{\rm fee}(u).
\end{equation}
These updates make resetting a self-financing intervention: a different exposure is carried forward together with its cash cost. Customer fills are recorded in full, and confirmed executions determine subsequent quote capacity.

For settlement map $\mathcal S$ and zero initial inventory, the primary monetary outcome is
\begin{equation}\label{eq:method-terminal}
 \Pi_T=c_T+(Mq_T)^\top\mathcal S(s_T)-c_0.
\end{equation}
Products A and B settle to last A price and twice that price in seven scenarios. In the LAST\_PRICE scenario each settles to its own last price. The controller can retain inventory through settlement; its final trade decision compares execution cost with terminal value. Risk preferences enter action selection separately from the recorded monetary ledger.

\subsection{Conventional and continuation-based controllers}
The conventional controller B4 uses public settlement basis and a fee-aware partial-target band. Its holding approximation is
\begin{equation}\label{eq:method-B4}
 \mathcal J(z;q)=\sum_im_ib_iz_i-\lambda T\sum_iz_i^2
 -\sum_i C_i(z_i-q_i)-\sum_i\operatorname{breach}_i(z_i).
\end{equation}
Here $b_i$ is the public settlement-basis term, $T$ the remaining duration, $\lambda$ the selected risk preference, and $C_i$ the exchange cost. In scenarios 0--6, $b_A=0$ and $b_B=2s_A-s_B$; both basis terms are zero under LAST\_PRICE settlement. The breach term belongs to the model objective; actual penalties follow the engine contract. A displacement threshold and partial-target fraction determine when and how far B4 moves toward its fee-aware optimum. Targets are rounded to valid lots, then fees and values are recomputed. The method permits opening exposure when its public basis value exceeds the cost.

R2B evaluates the same B4 target alongside retaining inventory, zero inventory, and quarter-, half-, and three-quarter reductions of current inventory. The reference continuation for an action followed by baseline policy $b$ is
\begin{equation}\label{eq:method-baselineQ}
 Q_k^b(x,a)=g_k(x,a)+\sum_{x'}P_k(x'\mid x,a)V_{k+1}^b(x').
\end{equation}
Here $x$ is the sufficient model state, $g_k$ the expected one-step reward, $P_k$ the transition row, and $V^b$ the value of following baseline $b$. The exact finite-state construction and its improvement conditions are derived in the supplement. The implemented R2B approximates this continuation using the observed RFQ batch and at most three remaining intervals. It freezes public basis inside the calculation, uses the specified future fill/size/side law, and values later B4 actions and terminal residual. Every candidate is reassessed after lot and tick rounding. R2B replaces the conventional action only when a candidate's computed advantage exceeds 0.002 currency units; unsupported states use B4. The complete recurrence and its timing conventions are given in the supplementary algorithm specification.

Both controllers receive current public fields and their own outcomes. The primary quote-price formula uses the same edge and basis terms with its own-inventory term set to zero. Actual inventory still governs admission, so their different holdings can create different fills even when both quote the same RFQ price. Customer outcomes are reconciled and exchange actions confirmed before new capacity is credited. Brownian cost calculations and forward response analysis supply the analytical background; the trading comparison evaluates B4 and R2B with response adaptation disabled.

\subsection{Comparative estimand and inventory constraints}

Let $p$ denote a complete shared quote/hedge parameter package, $m$ the quote-price mode, and $L$ the exposure allocation. Let $\Pi_c(p,m,L;\omega,f)$ be raw terminal monetary PnL for controller $c\in\{\mathrm{B4},\mathrm{R2B}\}$ on primitive price/customer path $\omega$ with opponent family $f$. The contrast is
\begin{equation}\label{eq:estimand}
 \Delta(p,m,L)=\frac18\sum_{s=0}^7\E_{\omega\mid s}\left[
 \frac12\sum_{f=1}^2\{\Pi_{\mathrm{R2B}}(p,m,L;\omega,f)
                       -\Pi_{\mathrm{B4}}(p,m,L;\omega,f)\}\right].
\end{equation}
The two opponent repetitions are averaged within the same independent path. The primary fixes the B4-validation-selected package, quotes independent of own inventory, and the wider rectangle. Other packages, quote modes, and the tighter rectangle form descriptive secondary comparisons, preserving the primary estimand while revealing how the result varies across design choices.

For two unit-multiplier products define
\begin{equation}\label{eq:envelope}
 \mathcal C_L=\{q:|q_A|\le L,\ |q_B|\le L/2\}.
\end{equation}
The primary uses $L=20$ and the tighter comparison $L=10$. The public contract limits remain $|q_A|\le50$, $|q_B|\le25$. These private rectangles intersect the public limits before admission, actual target rounding, value evaluation, and future admissibility.

For $q\in\mathcal C_L$, $|q_A|+2|q_B|\le2L$. This gross A-equivalent loading proxy describes the inventory allocation. The rectangle is a strict subset of the corresponding gross-exposure ball and assigns capacity across products in advance. The experiment therefore holds admissible positions fixed and reports realised exposure and downside separately. The LAST\_PRICE scenario uses its specified settlement rule when computing final PnL.

\fig{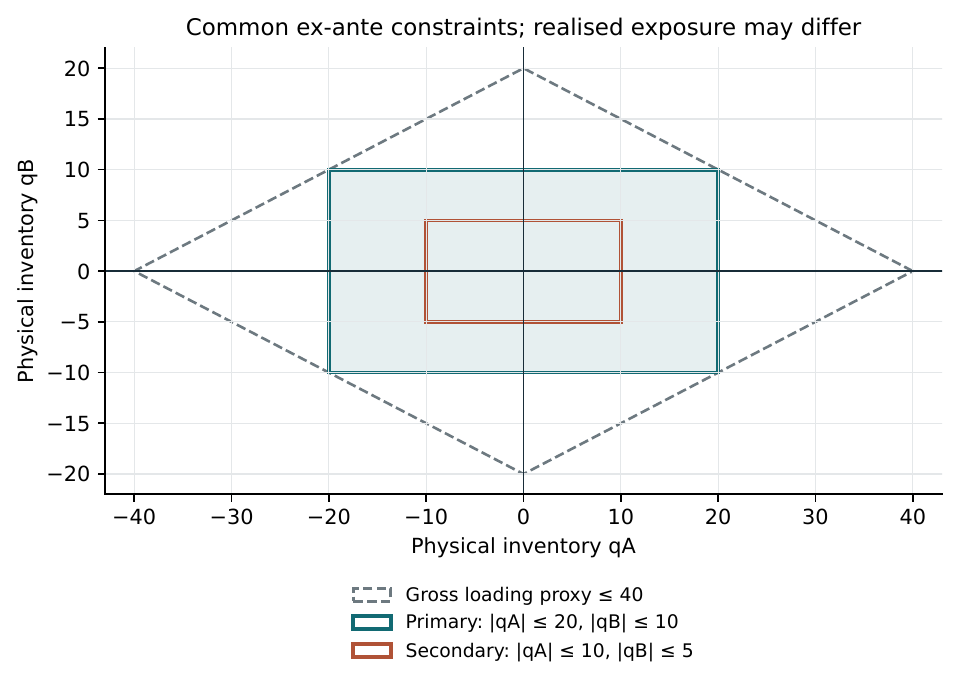}{0.86}{The two predeclared private inventory rectangles and the wider gross loading bound. Every point in the wider rectangle satisfies the gross bound. The rectangles set common ex-ante action constraints; realised exposure and downside are measured as policy outcomes.}

All possible live-quote fill subsets and pending execution outcomes must fit the private rectangle. A proposed hedge supplies capacity only after execution is confirmed. Realised customer fills are always booked in full, and any private-bound failure is recorded separately from cash accounting. Risk, participation, and downside are retained as outcomes across all sessions. The fixed rectangle makes admissibility directly checkable from the current inventory and reserved outcomes, without an additional remaining-budget state.

\subsection{Simulation design and policy selection}
Eight equally weighted synthetic scenario laws vary basis persistence, volatility, regime changes, and terminal settlement. Development uses standard and wide opponent quote laws. Two final opponent structures are held out from parameter selection: one quotes more tightly for larger RFQs and one shifts fair value using current public basis. Their quote rules are fixed, and neither sends exchange hedges. Separate random streams generate factor prices, basis innovations, customer attributes, opponents, and RFQ-keyed ties. Each policy combination shares the same exogenous price/customer tape on a path.

Each controller receives the same 24 joint parameter packages in each rectangle/quote-mode configuration. Twelve training cases per package give 2,304 tuning executions. Each controller nominates its best training package; both controllers then evaluate both nominations using eight scenarios, twelve new paths per scenario, and two development opponents. This produces 3,072 validation executions on 96 independent paths. The primary package is the B4 validation selection; the R2B selection supplies secondary transfer comparisons. All policy choices are fixed before final execution.

The final design crosses two controllers, two selection labels, two rectangles, two quote modes, and two opponent families on each independent path. The wider rectangle and fixed-price rule define the primary configuration. Raw PnL is the primary outcome. Fees, customer fills, exchange activity, squared inventory/loading exposure at price innovations, and empirical downside summaries describe the associated trading behaviour.

\subsection{Sample planning, inference, and numerical validation}
Pilot paired differences are averaged over opponent repeats. With within-scenario variance $\widehat\sigma_s^2$, the prospective sample rule is
\begin{equation}
 \widehat\sigma_{\rm eff}^2=\frac18\sum_{s=0}^7\widehat\sigma_s^2,\qquad
 N_{\rm req}=\left\lceil(1.960+0.842)^2\widehat\sigma_{\rm eff}^2/(2-1)^2\right\rceil.
\end{equation}
The normal planning approximation targets 80\% power for a gain of two against materiality one. The allocation is rounded to a multiple of eight, with a floor of 1,024 and cap of 4,096 independent paths. The selected allocation and cap status are reported with the results.

Inference uses 5,000 bootstrap replicates resampling complete paths within each fixed scenario stratum. Both opponent repeats remain within their path. A two-sided 95\% interval evaluates the primary R2B-minus-B4 contrast. A lower endpoint above one identifies the declared material gain; an interval entirely inside the predeclared equivalence band identifies practical equivalence. Other configurations and scenario summaries are descriptive. Repeated policy labels retain their scheduled identity while inference counts independent paths.

A separately implemented replay reconstructs every trade's principal, fee, inventory, settlement, and monetary contribution. It checks quote-price formulas, all-subset customer/pending capacity, source and tape hashes, policy selection, the planning rule, and the primary bootstrap. A 32-execution prefix verifies economic agreement between sequential and parallel execution. The full audit, analytic checks, calibration diagnostics, and implementation regressions are documented in the supplement.

\section{Results}
\subsection{Study sample and validation}
The tuning and validation stages completed 2,304 and 3,072 policy executions. The effective within-stratum pilot variance was 289.1408. The planning calculation required 2,271 independent paths; equal allocation across scenarios gave \FinalPaths{}, or 284 per scenario, within the 4,096-path cap. The final sample therefore follows the prospective planning rule.

The final study completed \FinalSessions{} executions and a separate 32-execution sequential/parallel reproducibility check. The statistical sample consists of \FinalPaths{} independent paths, with all scheduled paths retained and all parameters fixed before final execution. The raw replay checked every final session, 489,100 own trades, and 33,374,978 capacity traces; its maximum cash discrepancy was below $8.74\times10^{-11}$ currency units. The supplement reports the complete audit and exposure checks.

Validation selected the same package under both selection labels in all four configurations. The primary wider-rectangle package has edge 0.16, basis-forecast weight 0.50, inventory skew zero, risk multiplier zero, band fraction 0.10, and partial-target fraction 0.50. Its zero inventory skew makes the wider fixed-price and inventory-price modes economically identical. The sixteen scheduled policy labels thus contain six unique economic cells and three distinct controller comparisons, evaluated on the same \FinalPaths{} paths. We retain every label in the complete tables and present the distinct comparisons below.

\subsection{B4 leads mean PnL under matched constraints}
Under the common B4-selected package, fixed causal quote prices, and wider inventory rectangle, B4 earns a mean monetary PnL of \PrimaryBandMean{} per session and R2B earns \PrimaryResetMean{}. The paired difference is
\begin{equation}
 \widehat\Delta=\PrimaryGap{},\qquad
 \mathrm{CI}_{95\%}=[\PrimaryLow{},\ \PrimaryHigh{}].
\end{equation}
The entire interval lies below zero: B4 has the higher mean monetary PnL in the declared mixture. This is the primary finding of the matched comparison. The predeclared decision thresholds are a material R2B gain of $+1$ and an equivalence band of $(-1,+1)$; the observed interval favours B4. The comparison holds information, quote-price rules, the selected package, and admissible inventory fixed while allowing each controller's decisions to determine its trading outcomes.

\begin{table}[htbp]\centering\small
\begin{tabular}{lrr}\toprule
Primary outcome & B4 & R2B\\\midrule
Mean monetary PnL & 8.3337 & 6.8864\\
5\% PnL quantile (descriptive) & -40.8498 & -31.2993\\
Customer fills/session & 1.1142 & 1.7388\\
Mean fees/session & 1.2088 & 0.9334\\
Mean squared loading proxy & 325.2487 & 209.1128\\
\bottomrule\end{tabular}
\caption{Primary outcomes under the shared package, wider inventory rectangle, and fixed-price rule. B4 earns more mean PnL; R2B pays fewer fees and carries lower measured exposure. The empirical quantile and exposure summaries describe the realised trade-off.}
\label{tab:primaryoutcomes}\end{table}

\fig{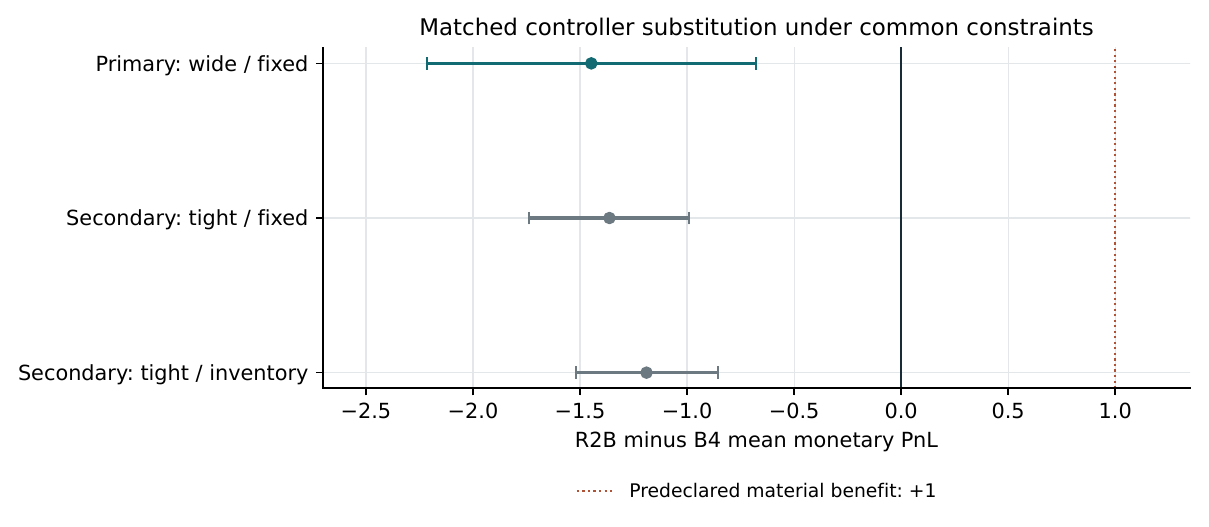}{0.95}{Paired R2B-minus-B4 mean differences for the three distinct controller comparisons. The wider fixed-price configuration is the predeclared primary; the tighter configurations describe sensitivity to the exposure envelope and quote mode. The dashed line marks the prospective material-gain threshold.}

\subsection{R2B reduces measured exposure and fees}
The controllers choose different holdings within the common inventory rectangle. R2B's mean squared loading proxy $(q_A+2q_B)^2$ is \ResetFactorSquare{}, versus \BandFactorSquare{} for B4, a reduction of about 35.7\%. Its mean squared B inventory is 52.0427 versus 81.0071. Mean fees are 0.9334 versus 1.2088, about 22.8\% lower. The observed fifth PnL percentile is \ResetQFive{} for R2B and \BandQFive{} for B4; R2B's worst observed session is also less negative.

Together, these outcomes describe the economic trade-off measured by the benchmark: B4 earns more on average and carries greater exposure, while R2B pays fewer fees and has a less negative empirical lower percentile. Reporting money, activity, fees, and holdings separately makes that trade-off visible. Every final path keeps its original weight, so these are the outcomes of the prospectively specified comparison.

\fig{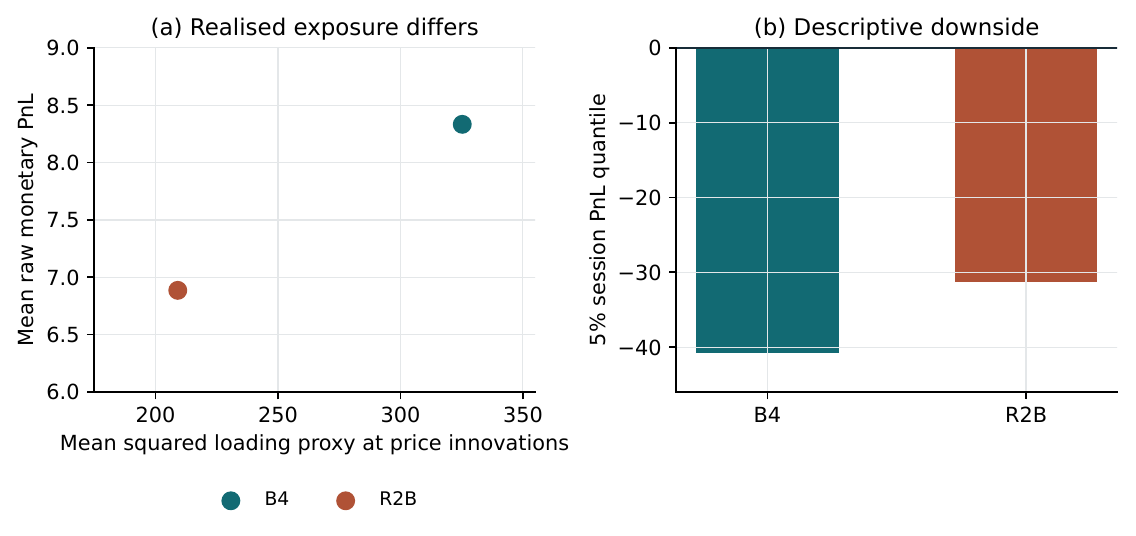}{1}{Exposure and lower-tail summaries for the primary policies. Left: mean monetary PnL against the mean squared loading proxy. Right: empirical fifth PnL percentile. These descriptive outcomes show the different holdings and PnL distributions generated within the common admissible envelope.}

\subsection{Accounting locates the PnL difference in price exposure}
There is an exact accounting decomposition into customer spread at matching, marked price movement, terminal settlement residual, exchange execution edge, fees, and penalties. In the primary pair, the R2B-minus-B4 component differences are approximately $-0.0747$ customer spread, $-1.6494$ price movement, $+0.0014$ terminal residual, and $+0.2754$ from lower fees. Exchange edge and penalties are zero. Their sum reconciles the monetary difference up to floating-point error.

R2B receives 1.7388 customer fills per session versus 1.1142 for B4, while customer spread revenue is 0.0598 versus 0.1345. Fill count and spread revenue therefore measure different aspects of activity. For both policies, price-movement and terminal-settlement components exceed customer spread. Exposure to the specified basis dynamics is the main source of positive average PnL in this environment.

\fig{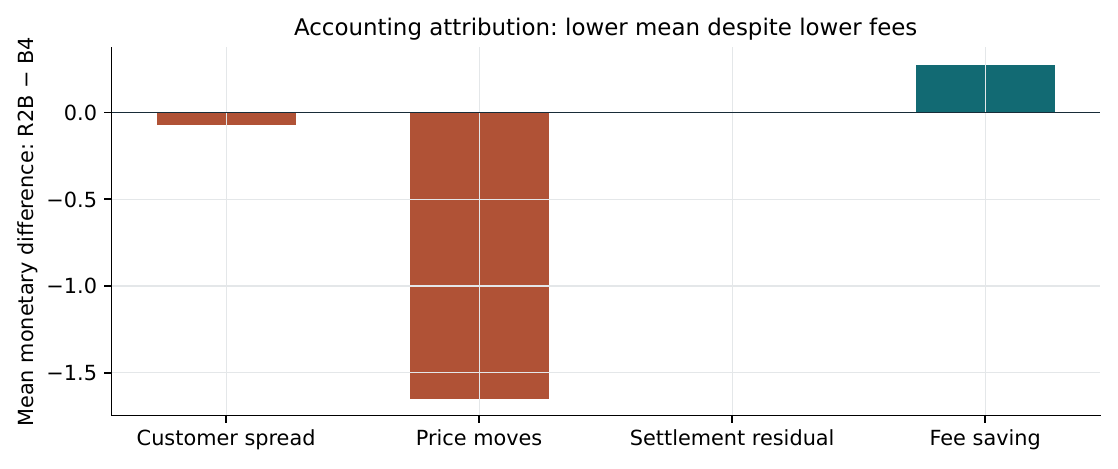}{0.93}{Accounting decomposition of the primary R2B-minus-B4 PnL difference. The positive fee contribution records R2B's lower fees. Lower price-move PnL accounts for the largest component of the mean gap.}

\subsection{Secondary comparisons and heterogeneity}
The two tighter-rectangle comparisons also favour B4 in mean PnL, as shown in \cref{tab:configpairs}. These are descriptive sensitivity comparisons. The tight fixed-price and inventory-price configurations select forecast weights 0.25 and 0.50 respectively. Both package-selection labels coincide within each configuration. The complete tables retain their labels, including small bootstrap simulation differences between interval endpoints for identical economic outcomes.

\begin{table}[htbp]\centering\small
\begin{tabular}{llrrr}\toprule
Rectangle & Quote rule & B4 mean & R2B mean & Mean gap\\\midrule
Wide & fixed & 8.3337 & 6.8864 & -1.4474\\
Wide & inventory & 8.3337 & 6.8864 & -1.4474\\
Tight & fixed & 4.9811 & 3.6186 & -1.3626\\
Tight & inventory & 5.0143 & 3.8249 & -1.1894\\
\bottomrule\end{tabular}
\caption{Four predeclared configuration pairs. Both selection labels choose the same package in each pair. Zero selected inventory skew makes the wider quote modes identical, leaving three distinct economic comparisons.}
\label{tab:configpairs}\end{table}

Seven of the eight scenario-specific primary mean differences favour B4. The LAST\_PRICE case favours R2B by 0.9413. This descriptive heterogeneity shows how settlement and basis dynamics change the intervention comparison, even with the same frozen policies.

\fig{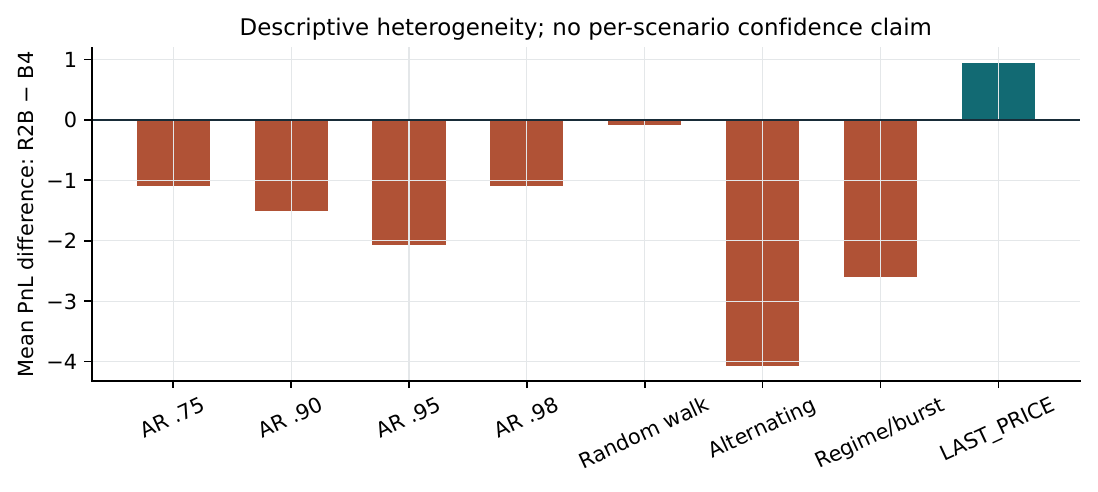}{0.95}{Descriptive primary mean differences across the eight predeclared scenarios. The LAST\_PRICE case replaces the terminal-basis relation with last-price settlement, changing the opportunity to benefit from retained exposure.}

\section{Discussion}
\subsection{The economic effect of the controller substitution}
The matched comparison separates intervention choice from advantages in information, parameter selection, and allowed holdings. B4 earns the higher mean PnL, while R2B pays lower fees and carries lower measured exposure. The accounting decomposition locates the largest gap in price-move revenue. R2B gives up more of that revenue than it saves in exchange costs, and its greater fill count generates less customer spread. These outcomes explain why mean PnL, trading activity, fees, and holdings should be reported together.

The primary result selects B4 for the stated mean-PnL objective. The lower exposure and empirical downside summaries for R2B identify a distinct risk-sensitive question. A dealer with a specified utility or portfolio-risk budget could prefer a different trade-off. That objective should be selected before policy tuning and evaluated with its own matched comparison.

\subsection{Implications for inventory-control research}
A self-financing controlled-walker model makes the intervention mechanism explicit: customer flow changes inventory, quotes influence its arrival law, and an exchange trade purchases a different continuation at a cost. The finite-state analysis describes how to value that choice when the kernel is known. The benchmark then measures an implemented approximation under reproducible event semantics and shared constraints.

Earlier whole-policy studies changed forecasts and risk preferences alongside the reset rule. Their positive results motivated the present matched design. The progression illustrates a general evaluation principle: first establish what changes between policies, then measure the incremental decision rule on fresh paths. Retaining the earlier cohorts in the supplement makes that progression inspectable.

The next modelling step is to compare the executed continuation approximation with an exact matching finite reference. That would separate the available control opportunity from action-ranking error. For response adaptation, the analytical and calibration studies in the supplement provide a defined starting point: compare a validated local response update with direct adaptation under the same information and evaluation budget.

\section{Limitations}

The empirical conclusions apply to the declared synthetic setting. Prices are exogenous, the eight scenario laws are specified in advance, and final opponents use public-feature quote heuristics with empty hedge actions. Strategic competition, finite-depth execution, market impact, and a calibrated joint fill/markout law require additional models and evidence. The two-product study uses fixed inventory allocations; the A-equivalent loading proxy omits basis and idiosyncratic risk and is not PnL variance or an exact LAST\_PRICE settlement exposure. Common position bounds define admissible actions, while realised variance, drawdown, and utility remain policy outcomes.

R2B uses an assumed RFQ law and truncated continuation. The executed kernel has no matching exact oracle in this study. The observed mean loss therefore leaves approximation quality and the available intervention opportunity unresolved. The finite-model improvement result applies under its stated sufficient-state, kernel, reward, and feasibility assumptions. The Brownian and response results likewise concern their specified model families. These derivations organise the analysis alongside established dealer-control and resetting literature; their scope does not extend to a general market-optimality or literature-priority claim. The high-dimensional physical motivation remains background: the experiment uses neither reinforcement learning nor a dynamical mean-field approximation.

The primary interval uses independent generated paths, fixed scenario weights, and approximate bootstrap coverage. The power calculation uses pilot variance, whose transfer to new opponents is an assumption. The common 24-package search is bounded. Duplicate policy labels share observations, the tighter quote-mode comparisons also change forecast weight, and secondary intervals carry no simultaneous-coverage guarantee. The fifth percentile is descriptive. The negative primary comparison establishes neither practical equivalence nor a universal rejection of partial resetting; its lower-exposure outcome also prevents an overall risk-dominance conclusion. The monetary decomposition reconciles the ledger rather than identifying causal mediation through individual trading channels.

The raw audit reuses a previously verified ledger routine and reconstructs reservation/pending arithmetic from archived participant traces rather than a complete exchange-action log. It checks reproducibility within this implementation; external human peer review and validation against another trading environment remain separate steps. Earlier fill-model and markout-transfer failures are retained in the supplement. The successful controlled calibration is specific to its assigned law, and a fitted standard deviation or chosen hysteresis margin is not the uniform error bound required by the finite guard. Support changes, ticks, deterministic target changes, and large perturbations require explicit treatment beyond smooth local response.

\section{Conclusion}

Cost-aware inventory resetting is a concrete control problem: each intervention changes cash and exposure, pays execution costs, and changes the value of future customer flow. This paper connects that problem to self-financing accounting, finite continuation control, Brownian cost diagnostics, and forward response analysis, and evaluates it with a prospectively specified attribution benchmark.

The matched study favours conventional B4 in mean PnL and records lower fees and measured exposure for R2B. Its contribution is a clear economic comparison supported by executable event semantics, independent raw replay, and complete comparative evidence. The framework gives researchers and practitioners a reproducible way to test partial intervention ideas, distinguish whole-policy gains from reset-rule effects, and identify the next model improvement.

\section*{Declarations}

\paragraph{Acknowledgements.}
The authors acknowledge the International Centre for Theoretical Sciences (ICTS) for hosting the Bangalore School on Statistical Physics XVII 2026 (ICTS/BSSP2026/08), during which some of the ideas developed in this work were conceived.


\paragraph{Data and code availability.}
The research code, experiment configurations, and aggregate
results are available at
\url{https://github.com/nalin-dhiman/interiit_15_quant}.
Complete raw simulation archives are not included in the public
repository. Third-party SDK files and supplied datasets are not
redistributed; reproducing the SDK-based experiments requires
separate access to the verified SDK.

\paragraph{Competing interests.}
The authors declares no competing financial or non-financial interests.

\paragraph{Funding.}
This research received no external funding.

\paragraph{Ethics statement.}
This study uses computational simulations and does not involve
human participants or animal experiments.

\begingroup\raggedright\bibliographystyle{plainnat}\bibliography{references}\endgroup


\includepdf[pages=-]{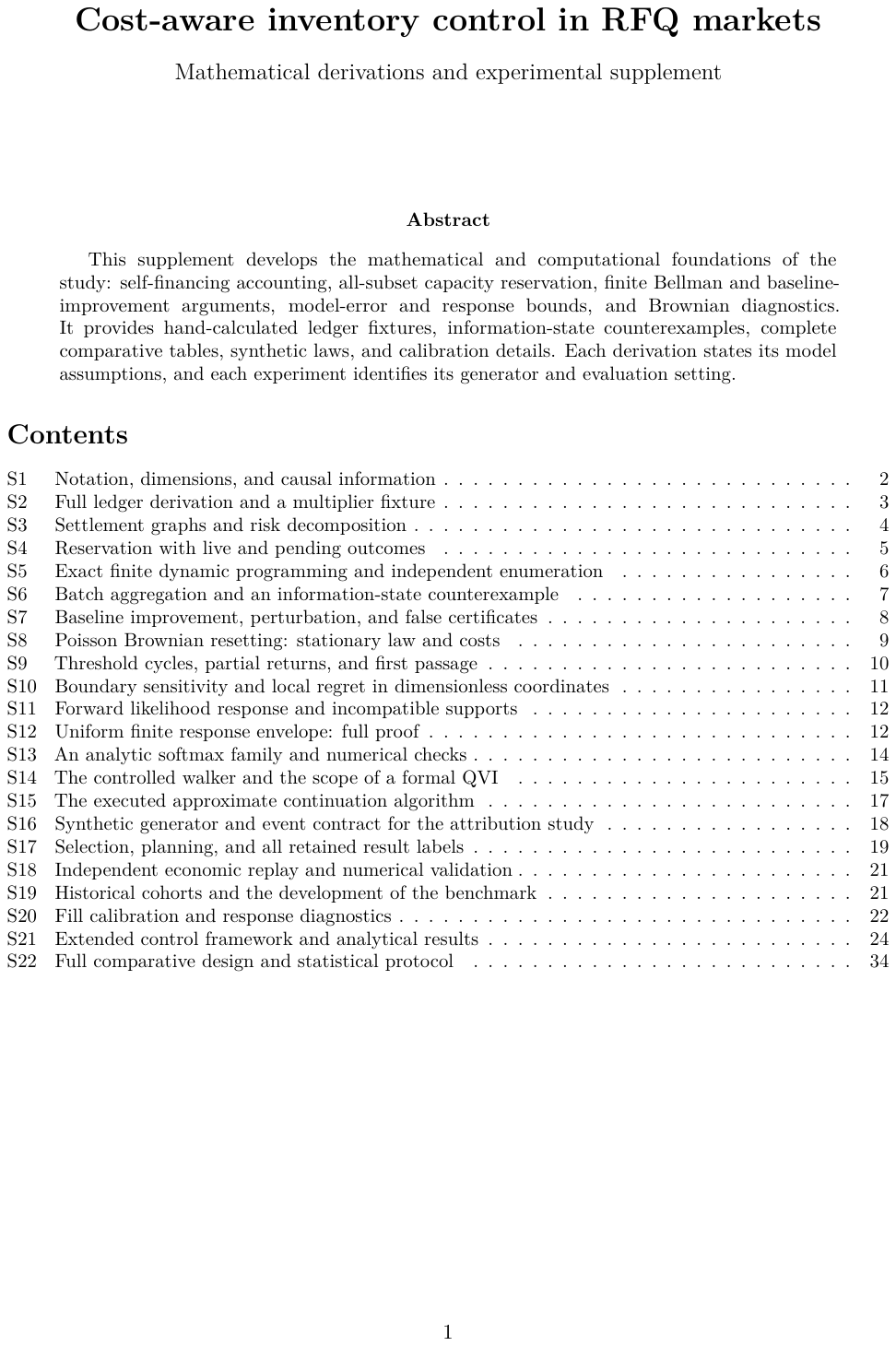}


\end{document}


\maketitle
\begin{abstract}
This supplement develops the mathematical and computational foundations of the study: self-financing accounting, all-subset capacity reservation, finite Bellman and baseline-improvement arguments, model-error and response bounds, and Brownian diagnostics. It provides hand-calculated ledger fixtures, information-state counterexamples, complete comparative tables, synthetic laws, and calibration details. Each derivation states its model assumptions, and each experiment identifies its generator and evaluation setting.
\end{abstract}
\setcounter{tocdepth}{1}\begingroup\small\setlength{\parskip}{0pt}\tableofcontents \endgroup\clearpage
\section{Notation, dimensions, and causal information}
\begin{longtable}{p{.17\textwidth}p{.77\textwidth}}\toprule
Symbol & Definition and units\\\midrule\endhead
$q_i$ & Physical units of product $i$, signed positive for a dealer long.\\
$c$ & Cash, measured in currency units.\\
$m_i$ & Currency conversion multiplier per unit times one quoted price unit; fixed positive in the accounting results.\\
$s_i,p_i$ & Public reference and transaction prices, in quoted price units.\\
$d_o$ & Customer sign: $+1$ BUY, $-1$ SELL. Dealer inventory change has the opposite sign.\\
$z_o,F_o$ & RFQ quantity and its final own-fill indicator.\\
$u_i$ & Signed dealer exchange quantity, positive for a purchase.\\
$C(u)$ & Actual monetary intervention cost; principal is accounted for separately.\\
$\mathcal S$ & Terminal settlement price map.\\
$\Sigma$ & Conditional covariance rate of traded-price changes, symmetric positive semidefinite.\\
$D$ & Inventory diffusion in the Brownian diagnostic, units quantity$^2$/time. It is distinct from $\Sigma$.\\
$a$ & Brownian holding-cost coefficient, currency/(quantity$^2$ time).\\
$K,c_{\rm prop}$ & Fixed reset cost in currency and proportional reset cost in currency/quantity. The extended control framework writes the latter as $c$ in Brownian formulae.\\
$P_k,g_k,f_H$ & Finite transition kernel, expected step reward, and terminal reward.\\
$b,Q^b$ & Fixed baseline policy and value of one candidate action followed by that baseline.\\
$\theta,\Delta$ & Model parameter and its perturbation; use fixed dimensionless coordinates for multivariate local-order statements.\\\bottomrule
\end{longtable}

The observed filtration $\mathcal F_t^{\rm obs}$ contains information delivered by time $t$: public prices, RFQs, acknowledgements, own executions, public outcomes, and past actions. A permissible action is measurable with respect to that filtration. A simulator can retain hidden state to generate outcomes, but a policy cannot read it.

Cash may be omitted from a reduced control state only when future rewards, transition laws, financing constraints, and feasible actions permit the chosen cash-additive reduction. A nonlinear utility of terminal wealth usually changes that reduction. A belief state can restore the Markov property under partial observation if its update and sufficient-statistic assumptions are specified. Simply appending a volatility estimate does not prove sufficiency.

A causal markout feature and its label are different objects. A past signed return may be a quote-time feature. A later signed return is a response label, and cannot be moved into the earlier feature vector. Conditioning on having filled also changes the price distribution: unconditional forecasts and conditional adverse selection should not be interchanged.
\clearpage
\section{Full ledger derivation and a multiplier fixture}
For a customer trade, physical inventory changes by $h=-d_oz_oF_o$. The principal cash update is $-m_ihp_o=d_om_iz_op_oF_o$. At a fixed mark $s_i$,
\begin{align}
 \Delta W_o&=\Delta c_o+m_is_i\Delta q_i\\
 &=d_om_iz_op_oF_o-d_om_iz_os_iF_o\\
 &=m_iz_od_o(p_o-s_i)F_o.
\end{align}
A dealer sale at a price above the reference and a dealer purchase below it both have positive current spread contribution.

For exchange trade $u$ and a possible market-state change,
\begin{align}
 W'-W
 &=c-(Mu)^\top\bar p-C_{\rm fee}+(M(q+u))^\top s'
   -c-(Mq)^\top s\\
 &=-(Mu)^\top(\bar p-s)-C_{\rm fee}
   +(M(q+u))^\top(s'-s).
\end{align}
The identity includes any partial execution by using the \emph{returned} executed quantity and average price. A requested target is not an executed trade.

Consider multiplier $m=3$, initial cash 1,000, inventory five, and reference 100. An exchange sale of two units at 100 has unit fee $0.02+100\times3\times0.001=0.32$, hence total fee 0.64. It gives
\begin{equation}
 q=3,\qquad c=1{,}000+2\times3\times100-0.64=1{,}599.36.
\end{equation}
A subsequent customer BUY of one at 100.08 gives
\begin{equation}
 q=2,\qquad c=1{,}599.36+3\times100.08=1{,}899.60.
\end{equation}
Initial marked wealth is $1{,}000+5\times3\times100=2{,}500$. Current marked wealth is $1{,}899.60+2\times3\times100=2{,}499.60$, a change of $-0.40$. The decomposition is fee $-0.64$ plus customer spread $3\times0.08=0.24$. If settlement is 101, the remaining inventory adds six, and terminal wealth gain is 5.60. No loss disappeared.

For a sequence of events, sum customer spread at each matching reference, exchange execution edge, price-move gains on actual held inventory, terminal residual, and negative fees/penalties. This is an accounting decomposition, not an attribution of causal alpha. The same realised path can have a positive price contribution because the policy took exposure, because the generator had predictable structure, or by chance.

Rounding must precede valuation. For example, a binary floating-point quantity near 0.7 minus a target near 0.2 can lie slightly below 0.5. A floor-to-0.1-lot helper may then return a sale of 0.4, leaving approximately 0.3. The economically relevant state is that actual rounded result. Replacing it by the intended decimal target hides a quantity error. The exact rounding convention is part of the model and should be tested at boundaries.
\clearpage
\section{Settlement graphs and risk decomposition}
Suppose terminal prices are affine functions of root settlements,
\begin{equation}
 \mathcal S_i=a_i+\sum_rL_{ir}\zeta_r.
\end{equation}
Then final marked inventory is
\begin{equation}
 (Mq)^\top a+(L^\top Mq)^\top\zeta.
\end{equation}
The vector $f=L^\top Mq$ is exact exposure to the specified terminal roots. If formulae reference intermediate products, substitute recursively in topological order. A cycle makes this procedure undefined unless an independent simultaneous-equation settlement rule is supplied.

For example, product A settles to its last price and B to twice A. With unit multipliers, $q_A+2q_B$ is the root exposure. Holdings $q_A=-2,q_B=1$ have zero terminal root exposure. Intraday wealth nevertheless equals $c-2s_A+s_B=c+\text{basis}$, so changing basis creates intraday risk. Individual inventory limits also remain separate.

For intraday price covariance rate $\Sigma$, a low-rank representation is
\begin{equation}
 \Sigma\approx L_f\Omega L_f^\top+\operatorname{diag}(\nu_1,\ldots,\nu_n),
 \qquad \nu_i\ge0.
\end{equation}
The $L_f$ here are statistical price loadings; they need not equal terminal settlement loadings $L$. The risk quadratic is $(Mq)^\top\Sigma(Mq)$. Dropping $\nu_i$ can assign zero risk to a residual portfolio with nonzero idiosyncratic variance. Such a representation must be validated out of sample, including residual directions that a policy might choose.

Directed dynamics require a different matrix. In a linear predictive model $y_{t+1}=Ay_t+\varepsilon_{t+1}$, $A$ can be asymmetric. For
\begin{equation}
 A=\begin{pmatrix}0.5&10\\0&0.5\end{pmatrix},
\end{equation}
both eigenvalues are 0.5, yet a perturbation in the second coordinate initially amplifies the first by ten. A finite-horizon measure such as $\max_{k\le H}\|A^k\|$ or propagated covariance is therefore more informative about transient risk than eigenvalue signs alone. This is a predictive example, not a claim of causal price impact.

The conventional factor holding objective combines terminal root exposures with a diagonal preference. Its positive semidefinite matrix specifies the control objective. An intraday covariance model would additionally require statistical estimation and validation. Scalar and factor risk coefficients have different units and are interpreted and tuned accordingly.
\clearpage
\section{Reservation with live and pending outcomes}
Let customer-BUY RFQs remove quantities $b_1,\ldots,b_r>0$ and customer-SELL RFQs add $a_1,\ldots,a_s>0$. For arbitrary indicators $F_j,G_k\in\{0,1\}$,
\begin{equation}
 q'=q-\sum_{j=1}^rb_jF_j+\sum_{k=1}^sa_kG_k.
\end{equation}
Termwise bounds imply
\begin{equation}
 q-\sum_jb_j\le q'\le q+\sum_ka_k.
\end{equation}
Thus the interval inclusion criterion in the extended control framework is sufficient for \emph{every} subset, irrespective of dependence. It is not necessary in a model that rules out some subsets, but relaxing it requires explicit justified restrictions on the joint fill law.

For a concrete failure of netting, take current inventory zero and limits $[-5,5]$. A BUY and a SELL RFQ each have size ten. Their net size is zero if both fill, but either one alone breaches a limit. Counting their sizes as cancelling before resolution is unsound.

If a pending exchange order has possible inventory change in $[u_-,u_+]$, conservative reservation becomes
\begin{equation}
 [q+u_--Z_B,\ q+u_++Z_S]\subseteq[-L_-,L_+].
\end{equation}
The set of possible executions should follow verified order semantics. A rejected hedge contributes zero, not its desired target. A replacement quote cannot release the old quote's capacity until the old exposure is known to be absent. If old and replacement versions are mutually exclusive for one RFQ, the conservative set can reserve their union of possible quantity outcomes rather than falsely assume both versions execute; the matching rule must justify that exclusivity.

For the studied exchange rejection rule, define excess $e(q)=\max(0,q-L_+,-L_--q)$. A requested exchange trade is rejected for worsening a breach when $e(q+u)>e(q)+10^{-12}$; the tolerance is part of the numerical rule. Crossing from one side to the other is not automatically rejected. With limits $[-2,2]$, moving from $q=5$ to $q=-5$ has the same excess three and is permitted by this test; moving to $-6$ has excess four and is rejected. The target-band policies may impose a stricter feasible candidate set of their own, which must be distinguished from the exchange rule.

Customer fills are external outcomes. If one breaches a limit, the ledger records the full fill and the specified penalty/recovery process. A controller can avoid admitting a new quote, withdraw an existing one through the proper mechanism, or make a feasible improving exchange action. It cannot edit the realised customer quantity to fit its preferred model.

Acknowledgement tests verify local state transitions for delayed and rejected replacements, withdrawal versus omission, stale versions, partial acceptance, deadline races, and unexecuted exchange actions. The reconciled barrier waits for outcomes and actual executions before crediting new capacity. Together, these checks define the execution semantics used by the study.
\clearpage
\section{Exact finite dynamic programming and independent enumeration}
Consider finite sets $\mathcal X_k$ and nonempty $\mathcal A_k(x)$, a finite horizon $H$, stochastic rows $P_k$, bounded rewards $g_k$, and terminal $f_H$. A policy can depend on the observed history, but the declared state is sufficient: conditional transitions and rewards depend on the history only through $(k,x,a)$.

At $H$, $V_H=f_H$. Suppose $V_{k+1}$ is the best achievable continuation. Conditional on $(x,a)$, any policy has expected reward at most
\begin{equation}
 g_k(x,a)+\sum_{x'}P_k(x'\mid x,a)V_{k+1}(x').
\end{equation}
If the current action is randomised, its value is a convex combination of these finitely many numbers. Their maximum is attained. Following a maximiser and then an optimal continuation attains equality. Induction proves the Bellman recursion.

A tiny independent oracle enumerates each deterministic policy and every successor path. For policy $\pi$ and initial state $x_0$, its value is the finite sum
\begin{equation}
 \sum_{x_1,\ldots,x_H}\left\{\prod_{k=0}^{H-1}P_k(x_{k+1}\mid x_k,\pi_k(x_k))\right\}
 \left\{\sum_{k=0}^{H-1}g_k(x_k,\pi_k(x_k))+f_H(x_H)\right\}.
\end{equation}
For two states, two actions, and three decision times, there are $2^{2\times3}=64$ deterministic state/time policies. This oracle does not use the Bellman value recursion, so agreement tests two independent constructions of the same finite quantity.

Complete-path enumeration checks values independently of the Bellman recursion. Its numerical evidence is reported separately from the analytic proof; a grid check does not establish a bound outside that grid.

Enlarging the feasible action set in an unchanged known model weakly increases its optimum because every original policy remains feasible. This provides a useful implementation check. Economic evaluation then tests whether the additional actions improve performance under the experimental generator.

A continuous-state limit is a separate mathematical problem. A proof would need the appropriate approximation scheme, boundary/terminal conditions, consistency, stability, and convergence argument. None follows from exact enumeration of a finite array.
\clearpage
\section{Batch aggregation and an information-state counterexample}
Fix a current public state $x$ and a feasible rounded post-exchange inventory $z$. Admission, quote prices, and model fill probabilities are determined before the batch resolves; each can depend on $z$. For order $i$, let net inventory jump be $\delta_i=-d_iu_i$ and current marked reward $r_i=u_im_id_i(p_i-s_i)$. For a fill vector $B$, write
\begin{equation}
 \Delta(B)=\sum_iB_i\delta_i,\qquad R(B)=\sum_iB_ir_i.
\end{equation}
Define net-delta probability and unnormalised reward mass
\begin{equation}
 K_z(d)=\Pp(\Delta=d\mid z,x),\qquad
 M_z(d)=\E[R\one_{\{\Delta=d\}}\mid z,x].
\end{equation}
If cash/reward enters linearly and the future continuation depends on the batch only through $(z,d,x)$, then
\begin{equation}\label{eq:group}
 V(z;q,x)=-C(z-q)+\sum_d\{M_z(d)+K_z(d)G(z,d,x)\}.
\end{equation}
To prove it, expand the finite expectation over all $B$ and partition leaves by $\Delta(B)$. Continuation $G$ is constant within each group, while current reward is linear. No independence of reward and net delta is required. Independent Bernoulli probabilities supply one possible joint law, but the partition identity also holds for a known correlated law.

For an independent order with probability $p$, current bucket $(K,M)$ at delta $d$ contributes $(1-p)K,(1-p)M$ to the nonfill bucket and $pK,p(M+Kr)$ to the filled bucket at $d+\delta_i$. Using unnormalised reward masses is important; merging only probability and a single unweighted reward can be wrong.

Now consider two unit RFQs at reference one, one customer BUY and one SELL, each independently filling with probability one half. Neither-fill and both-fill histories both leave inventory zero and principal cash change zero. Suppose the next price is 0.5 after neither and 1.5 after both. With the full observed history, a dealer can sell one unit after neither and buy one after both, earning 0.5 in either case, with no fees and ample limits.

Conditional on net delta zero, these histories have equal probability. A policy that sees only net inventory averages the two future prices to one and obtains expected profit zero from either fixed trade. Formally,
\begin{equation}
 \E[\max_a\E(\Pi(a)\mid\text{history})\mid\Delta=0]=0.5,
 \qquad \max_a\E[\Pi(a)\mid\Delta=0]=0.
\end{equation}
The group has unconditional probability one half, so losing its signal loses 0.25 expected value. The error is omitted information and exchanging maximisation with conditional averaging, not the algebra of \cref{eq:group}. Retaining the signal repairs the state. A nonlinear wealth objective also needs more than the first reward moment: $R=\pm1$ equally has mean zero but second moment one.
\clearpage
\section{Baseline improvement, perturbation, and false certificates}
For a fixed baseline $b$, set $V_H^b=f_H$ and
\begin{equation}
 Q_k^b(x,a)=g_k(x,a)+P_k(x,\cdot\mid a)V_{k+1}^b,
 \qquad V_k^b(x)=Q_k^b(x,b_k(x)).
\end{equation}
Suppose selected policy $\pi$ satisfies $Q_k^b(x,\pi_k(x))\ge V_k^b(x)$ for every state/time. At terminal time values agree. If $V_{k+1}^\pi\ge V_{k+1}^b$, then stochastic weights give
\begin{equation}
 V_k^\pi=g_k^\pi+P_k^\pi V_{k+1}^\pi
 \ge g_k^\pi+P_k^\pi V_{k+1}^b
 =Q_k^b(x,\pi_k(x))\ge V_k^b.
\end{equation}
Backward induction proves nondecrease. A strict local switch need not improve the initial value if the switched state is unreachable.

If $|\widehat Q(a)-Q(a)|\le\epsilon$ simultaneously for all candidates, then
\begin{equation}
 Q(a)-Q(b)\ge\widehat Q(a)-\widehat Q(b)-2\epsilon.
\end{equation}
A strict threshold $>2\epsilon$ is enough for strict local improvement. It is not enough when the error premise is false. For example, estimates $\widehat Q=[0,0.3]$ and claimed $\epsilon=0.1$ select the second action, while true values $Q=[1,0]$ make that action worse. The actual error is one, exceeding the claimed bound. This is a counterexample to applying the rule without its premise, not a contradiction of the rule.

For two finite models, let value error at $h$ remaining steps be $e_h$. With shared action sets, reward bounds $R,G$, reward errors $\epsilon_g,\epsilon_T$, and row-$\ell_1$ transition error $\delta_P$, add and subtract $P\widehat V$ inside the Bellman expression. Stochastic rows contract the sup norm, and maximum over a common set is nonexpansive. Hence
\begin{equation}
 e_h\le e_{h-1}+\epsilon_g+\delta_P[(h-1)R+G],\qquad e_0\le\epsilon_T.
\end{equation}
Summing yields the finite model perturbation bound in the extended control framework. The same argument applies to a common fixed policy. With half-$\ell_1$ total variation convention, constants must be translated explicitly.

Useful error components include transition estimation, reward/settlement specification, numerical approximation, response truncation, and sampling. Summing valid simultaneous bounds gives a valid total bound. Summing a valid truncation bound and an unsupported fitted margin does not create a certificate. Empirical hysteresis can reduce repeated near-boundary trades, but it is a behavioural design choice unless its economic/error assumptions are separately proved.
\clearpage
\section{Poisson Brownian resetting: stationary law and costs}
Between resets, $Q_t$ is Brownian with generator $D\partial_{qq}$. Independent reset times form a rate-$r$ Poisson process returning to zero. For a stationary density,
\begin{equation}
 0=Dp''(q)-rp(q)+r\delta_0(q).
\end{equation}
Away from zero, the integrable solutions are exponential. Symmetry and normalisation give $p(q)=\frac\alpha2e^{-\alpha|q|}$ with $\alpha=\sqrt{r/D}$. The derivative jump satisfies $D[p'(0^+)-p'(0^-)]=-r$, balancing the point source. Thus mass is conserved despite outward Brownian diffusion.

For integer $k\ge0$, direct integration gives
\begin{equation}
 \E|Q|^k=\alpha\int_0^\infty q^ke^{-\alpha q}\dd q
 =\frac{k!}{\alpha^k}.
\end{equation}
In particular $\E|Q|=\sqrt{D/r}$ and $\E Q^2=2D/r$. Poisson compensator averaging gives reset cost rate $r[K+c\E|Q|]$, leading to
\begin{equation}
 g_P(r)=2aD/r+Kr+c\sqrt{Dr}.
\end{equation}
Differentiate and multiply by $r^2>0$:
\begin{equation}
 r^2g_P'(r)=Kr^2+\tfrac12c\sqrt D\,r^{3/2}-2aD.
\end{equation}
The right side is strictly increasing on $r>0$ whenever $K+c>0$, negative at zero, and divergent at infinity. Since cost diverges at both endpoints, its one root is the unique global minimum within this family.

For fixed-only cost, $c=0,K>0$,
\begin{equation}
 r_P^*=\sqrt{2aD/K},\qquad g_P^*=2\sqrt{2aDK}.
\end{equation}
For proportional-only cost, $K=0,c>0$,
\begin{equation}
 r_P^*=(4a\sqrt D/c)^{2/3},\qquad
 g_P^*=3\,2^{-1/3}(aD^2c^2)^{1/3}.
\end{equation}
When both costs vanish, increasing $r$ drives the model holding cost toward zero without a finite minimiser. That mathematical degeneracy does not imply a free implementable financial strategy: the diagnostic has omitted every execution constraint and customer-revenue interaction.

A stationary inventory distribution is a nonequilibrium steady distribution of this specified reset process; it is not evidence that a dealer market is in thermal equilibrium. The density construction follows the resetting framework of \citet{evans2011}, while the cost expressions here are elementary calculations for the chosen holding objective.
\clearpage
\section{Threshold cycles, partial returns, and first passage}
\subsection{Full-reset cycles}
Let $\tau_b$ be the first exit from $(-b,b)$. The expected remaining exit time $u(q)$ solves $Du''=-1$ with $u(\pm b)=0$, so
\begin{equation}
 u(q)=\frac{b^2-q^2}{2D}.
\end{equation}
The expected accumulated square $v(q)$ solves $Dv''=-q^2$ with the same boundary data, giving $v(q)=(b^4-q^4)/(12D)$. These identities can be justified by stopped It\^o formula with localisation, bounded-domain solutions, and finite mean exit time.

Starting each cycle at zero, its expected cost is $ab^4/(12D)+K+cb$, and mean duration $b^2/(2D)$. Renewal reward therefore gives
\begin{equation}
 g_B(b)=ab^2/6+2DK/b^2+2Dc/b.
\end{equation}
The stationary occupation density is triangular, $p_B(q)=(b-|q|)/b^2$ on $[-b,b]$. It integrates to one and has second moment $b^2/6$, agreeing with the cycle-average holding contribution.

Multiplying $g_B'(b)$ by $b^3$ gives $ab^4/3-2Dcb-4DK$. Dividing that expression by $b$ yields the strictly increasing function $ab^3/3-2Dc-4DK/b$, which crosses zero once. Thus the cost's unique critical point is its family minimum. Fixed-only and proportional-only results follow by substitution:
\begin{align}
 c=0:&\quad b_B^*=(12DK/a)^{1/4},\quad g_B^*=2\sqrt{aDK/3},\\
 K=0:&\quad b_B^*=(6Dc/a)^{1/3},\quad
 g_B^*=\tfrac12\,6^{2/3}(aD^2c^2)^{1/3}.
\end{align}
The ratio to Poisson resetting is $1/\sqrt6$ in the first regime and $3^{-1/3}$ in the second. Neither compares with all partial-control policies.

\subsection{An analytic partial-return illustration}
One can enlarge this \emph{auxiliary} family by resetting from $\pm b$ to $\pm\eta b$ with $0\le\eta<1$, retaining the sign. This calculation is not an additional trading experiment or a claim about the implemented finite RFQ controller. From the boundary-equation solutions,
\begin{equation}
 \E\tau=\frac{b^2(1-\eta^2)}{2D},\qquad
 \E\int Q_t^2\dd t=\frac{b^4(1-\eta^4)}{12D}.
\end{equation}
Symmetry gives the same joint cycle-duration/reward law from either starting sign. Strong Markov increments therefore justify the corresponding renewal averages. The partial displacement costs $K+c(1-\eta)b$, hence
\begin{equation}\label{eq:partialbrownian}
 g_\eta(b)=\frac{a(1+\eta^2)b^2}{6}
 +\frac{2DK}{(1-\eta^2)b^2}+\frac{2Dc}{(1+\eta)b}.
\end{equation}
For fixed $\eta<1$, its positive optimum solves
\begin{equation}
 \frac{a(1+\eta^2)b^4}{3}-\frac{2Dcb}{1+\eta}
 -\frac{4DK}{1-\eta^2}=0.
\end{equation}
For fixed-only cost the optimised value is $2\sqrt{aDK(1+\eta^2)/[3(1-\eta^2)]}$, increasing in $\eta$, so zero-target full resetting is best within this particular fixed-only family. With $K=0$, the limit $\eta\uparrow1$ approaches $ab^2/3+Dc/b$, a singular small-adjustment regime. No-accumulation and admissibility conditions change in that limit. This illustrates why the cost structure and allowed action family matter before borrowing a full-reset formula for partial hedging.

\subsection{First passage to danger}
With Poisson resets to zero, let $w(q)=\E_qT_L$ for the first hit of $\{-L,L\}$. The backward equation is
\begin{equation}
 Dw''-rw+rw(0)=-1,\quad w(\pm L)=0.
\end{equation}
Symmetry gives $w(q)=w(0)+[1-\cosh(q\sqrt{r/D})]/r$, and the boundary condition gives $w(0)=[\cosh(L\sqrt{r/D})-1]/r$. Its small-$r$ expansion recovers $L^2/(2D)$. Every independent cycle has positive probability of hitting before the next reset, so infinitely many surviving cycles have probability zero. The boundary is eventually reached for every finite $r$; resetting delays rather than eliminates danger.

\section{Boundary sensitivity and local regret in dimensionless coordinates}
Let $b^*(\theta)>0$ solve $F=ab^4/3-2Dcb-4DK=0$ with $D,a>0$ and $K+c>0$. At its root,
\begin{equation}
 ab^3/3=2Dc+4DK/b,
\end{equation}
so
\begin{equation}
 F_b=4ab^3/3-2Dc=6Dc+16DK/b>0.
\end{equation}
The implicit function theorem applies away from degeneracy. Since
\begin{equation}
 F_D=-2cb-4K,\quad F_a=b^4/3,\quad F_K=-4D,\quad F_c=-2Db,
\end{equation}
$\partial_\theta b=-F_\theta/F_b$ gives all four sensitivities in the extended control framework. At a zero cost component use an admissible one-sided perturbation; crossing to negative costs changes the model.

For local approximation orders, first choose fixed dimensionless coordinates. Otherwise the magnitude of a parameter vector can be changed merely by measuring time in seconds rather than minutes. On a compact neighbourhood assume $\|\nabla^2 b^*\|\le B$. Taylor's integral remainder gives
\begin{equation}
 |b^*(\theta+\Delta)-b^*(\theta)-\nabla b^*(\theta)^\top\Delta|
 \le B\|\Delta\|^2/2.
\end{equation}
Let $\tilde b=b^*(\theta)+\nabla b^*(\theta)^\top\Delta>0$. At the new interior optimum $b_1=b^*(\theta+\Delta)$, $\partial_bg_B(b_1;\theta+\Delta)=0$. If $|\partial_b^2g_B|\le L$ on the interval between $b_1$ and $\tilde b$, Taylor expansion in $b$ gives
\begin{equation}
 0\le g_B(\tilde b;\theta+\Delta)-g_B(b_1;\theta+\Delta)
 \le\frac L2|\tilde b-b_1|^2\le\frac{LB^2}{8}\|\Delta\|^4.
\end{equation}
If a rounded candidate differs from $\tilde b$ by at most $h_q/2$, replace the boundary error by $B\|\Delta\|^2/2+h_q/2$. A fixed grid error can dominate a small perturbation, so observing fourth-order local cost error requires a sufficiently fine compatible grid.

Counterexamples outside the domain are easy. At $K=c=0$ there is no finite optimum and the root degenerates. An imposed hard inventory limit can move the minimiser to a constrained boundary, where the derivative of cost at the optimum is no longer zero. A tick change or switch between competing control families can make the chosen target nonsmooth. Estimated parameters add an error term absent from this deterministic calculation. These do not refute the local proposition under its assumptions; they explain why the proposition cannot certify arbitrary financial adaptation.
\clearpage
\section{Forward likelihood response and incompatible supports}
Let $p_\theta(\omega)$ be a density on a common primitive space and $F_\theta$ an integrable payoff. Assume there is a neighbourhood on which the derivative of $F_\theta p_\theta$ is dominated by an integrable function. Then
\begin{align}
 \partial_\theta\int F_\theta p_\theta\dd\omega
 &=\int(\partial_\theta F_\theta)p_\theta\dd\omega
 +\int F_\theta\partial_\theta p_\theta\dd\omega\\
 &=\E_\theta[\partial_\theta F_\theta+F_\theta\partial_\theta\log p_\theta].
\end{align}
Common support and differentiability are substantive assumptions. A zero-probability event need not admit a regular score even if the finite expected value has a one-sided derivative.

For a discrete state path, the density is $\mu_\theta(x_0)\prod_kP_{k,\theta}(x_{k+1}\mid x_k,a_k)$ when actions/maps are fixed. Its log derivative is the initial score plus the sum of transition scores. If policy probabilities themselves are parameter-dependent, their likelihood derivatives must also be included when the chosen construction calls for them.

For continuous-time jumps, the path density is proportional to
\begin{equation}
 \mu_\theta(x_0)\prod_{j=1}^Nk_\theta(x_{t_j-},x_{t_j})
 \exp\!\left[-\int_0^T\lambda_\theta(X_t)\dd t\right].
\end{equation}
Taking its log derivative produces both the jump-rate sum and the negative escape-rate integral. The survival probability changes when rates change, even on paths with no jump. Omitting it fails even in a one-state counting example whose number of jumps changes with the rate.

When a common-support path action is available, write $p_\theta=e^{-\mathcal A_\theta}p_0$. For an admissible reversal $\vartheta$, define
\begin{equation}
 \mathcal D_\theta=\tfrac12(\mathcal A_\theta+\mathcal A_\theta\circ\vartheta),\quad
 \mathcal S_\theta=\mathcal A_\theta\circ\vartheta-\mathcal A_\theta,
 \quad\mathcal A_\theta=\mathcal D_\theta-\tfrac12\mathcal S_\theta.
\end{equation}
Thus the score is $\tfrac12\mathcal S'_\theta-\mathcal D'_\theta$, and response includes both time-antisymmetric and time-symmetric contributions. This algebra alone gives neither a thermodynamic entropy interpretation of $\mathcal S$ nor permission to use an inadmissible reversed path. Additional physical structure, such as local detailed balance, is needed for the entropy-flux interpretation.

A one-way reset may be allowed forward without its time reverse. Time-reversal decompositions then require an additional support construction; they are not justified by a valid forward derivative alone. The entropic--frenetic framework of \citet{maes2020} distinguishes directional and time-symmetric dynamical contributions under its assumptions. This work uses forward statistical response without assigning physical entropy to fees.

Consider a deterministic cash map $c'=c-p_\theta z$ for a fixed primitive fill. Complete state trajectories at distinct $\theta$ can lie on disjoint cash coordinates. Instead define a common primitive fill history and payoff $F_\theta$ that uses the appropriate cash amount. The explicit derivative of $F_\theta$ carries the price/fee change. This legitimate construction still requires common primitive support and does not allow an arbitrary deterministic target switch to be differentiated as if no support changed.

\fig{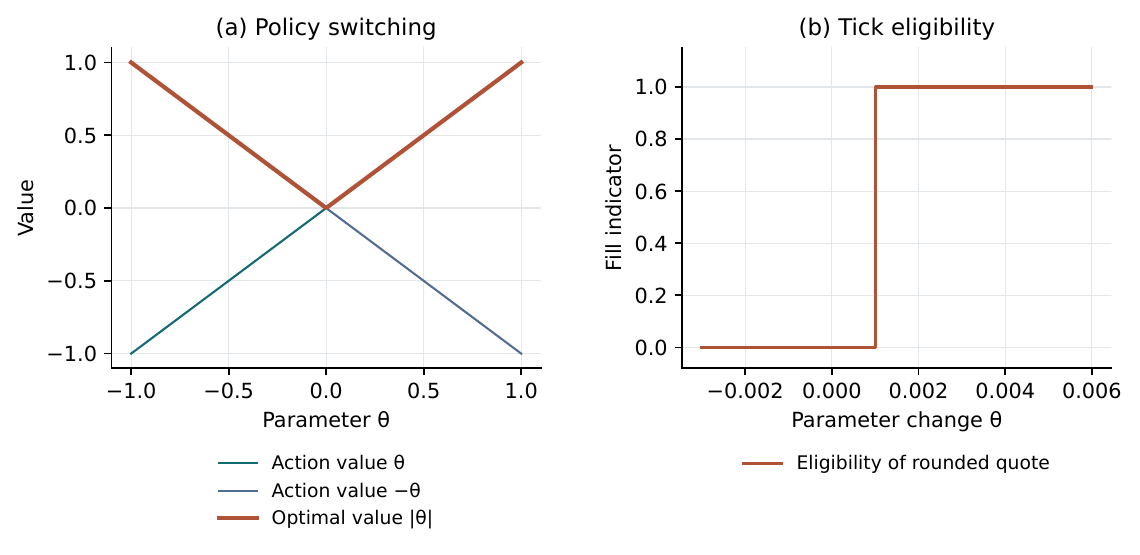}{0.83}{Mathematical boundary examples. Smooth fixed-action values can have a nonsmooth optimum, and tick rounding can turn a small finite parameter change into an eligibility jump. These are illustrations, not measured market responses.}

\section{Uniform finite response envelope: full proof}
Fix finite state/action sets, horizon $H$, a parameter interval $I$, and a fixed baseline $b$. Feasible action sets do not change with $\theta$. Assume sufficient state and twice continuously differentiable expected rewards, stochastic transition rows, and terminal payoffs throughout a neighbourhood of $I$. Endpoint one-sided derivatives can be handled by the corresponding integral Taylor formula.

Assume, uniformly over time, state, feasible action, and $\theta\in I$,
\begin{equation}
 \|P_\theta'\|_{1,\rm row}\le L_1,\quad
 \|P_\theta''\|_{1,\rm row}\le L_2,\quad
 |g_\theta^{(j)}|\le R_j,\quad |f_\theta^{(j)}|\le G_j\quad(j=0,1,2).
\end{equation}
Define $A_h,B_h,C_h$ as in the extended control framework. At terminal time the bounds follow by assumption. Suppose they hold for $h-1$ remaining steps. Finite differentiation gives
\begin{align}
 V&=g+PV_{\rm next},\\
 V'&=g'+P'V_{\rm next}+PV_{\rm next}',\\
 V''&=g''+P''V_{\rm next}+2P'V_{\rm next}'+PV_{\rm next}''.
\end{align}
A stochastic row has sup-norm operator bound one. The other row bounds give
\begin{align}
 \|V\|_\infty&\le R_0+A_{h-1},\\
 \|V'\|_\infty&\le R_1+L_1A_{h-1}+B_{h-1},\\
 \|V''\|_\infty&\le R_2+L_2A_{h-1}+2L_1B_{h-1}+C_{h-1}.
\end{align}
This proves the recurrences by induction. Replacing the first baseline action by any feasible candidate uses the same row/reward inequalities, so the envelope holds \emph{simultaneously} for all candidate first-action values.

Taylor's integral formula along the interval yields
\begin{equation}
 Q_{\theta_1}^b=Q_{\theta_0}^b+\Delta (Q^b)'_{\theta_0}
 +\int_0^\Delta(\Delta-u)(Q^b)''_{\theta_0+u}\dd u,
\end{equation}
with the oriented integral interpreted equivalently for negative $\Delta$. Hence the absolute remainder is at most $C_h\Delta^2/2$.

The second-derivative envelope can also be written
\begin{align}
 C_h={}&G_2+hR_2+L_2\left[hG_0+\frac{R_0h(h-1)}2\right]\\
 &+2L_1\left[hG_1+\frac{R_1h(h-1)}2
 +L_1\left\{\frac{G_0h(h-1)}2+\frac{R_0h(h-1)(h-2)}6\right\}\right].
\end{align}
Summing the recurrences proves this form. The bound can grow cubically with horizon and can be conservative. A small sampled discrepancy does not justify replacing it with a smaller unproved uniform number.

Let $Q_{\rm lin}=Q_{\theta_0}^b+\Delta(Q^b)'_{\theta_0}$, and $\epsilon_h=C_h\Delta^2/2$. Include the baseline action and switch only if $Q_{\rm lin}(a)-Q_{\rm lin}(b)>2\epsilon_h$. The true baseline-$Q$ advantage at $\theta_1$ is then positive. Applying the finite improvement induction proves $V_{\theta_1}^{\rm selected}\ge V_{\theta_1}^b$. This is a known-family, same-objective result. It never differentiates an argmax or certifies statistical estimation errors.
\clearpage
\section{An analytic softmax family and numerical checks}
Let primitive outcomes $j$ have positive baseline weights $p_0(j)$ and a fixed direction $d_j$:
\begin{equation}
 p_\theta(j)=\frac{p_0(j)e^{\theta d_j}}{\sum_\ell p_0(\ell)e^{\theta d_\ell}},
 \qquad \max_jd_j-\min_jd_j\le D_{\rm span}.
\end{equation}
With $\mu=\E_\theta d$ and $\sigma_d^2=\var_\theta(d)$,
\begin{equation}
 p_\theta'(j)=p_\theta(j)(d_j-\mu),\qquad
 p_\theta''(j)=p_\theta(j)[(d_j-\mu)^2-\sigma_d^2].
\end{equation}
For $d\in[l,u]$, $(d-l)(u-d)\ge0$ implies $\E d^2\le(l+u)\mu-lu$, hence
\begin{equation}
 \var(d)\le(u-\mu)(\mu-l)\le(u-l)^2/4.
\end{equation}
Cauchy--Schwarz then gives $\sum_j|p_\theta'(j)|\le D_{\rm span}/2$. Also
\begin{equation}
 \sum_j|p_\theta''(j)|
 \le\E[(d-\mu)^2]+\sigma_d^2\le D_{\rm span}^2/2.
\end{equation}
Grouping primitive outcomes by a fixed next-state map cannot increase either row-$\ell_1$ norm. Thus $L_1=D_{\rm span}/2$ and $L_2=D_{\rm span}^2/2$ are valid analytic transition constants.

For affine primitive payoff $r_\theta(j)=c_j+\theta s_j$, suppose $|r_\theta(j)|\le r_0$ over the whole interval and $|s_j|\le r_1$. Expected reward $g_\theta=\sum_jp_\theta(j)r_\theta(j)$ satisfies
\begin{equation}
 R_0=r_0,\qquad R_1=L_1r_0+r_1,\qquad R_2=L_2r_0+2L_1r_1.
\end{equation}
The cross term is the contribution of the explicit payoff derivative. Terminal derivative bounds are separate assumptions.

The analytic row bounds above hold on the stated parameter interval. Finite-difference and complete-path checks can illustrate the implementation without replacing that uniform proof.

The code rejects invalid/nonfinite constants, overflow, and unsupported derivative rows. Such checks do not certify floating-point roundoff. The mathematical inequalities above use real arithmetic; a machine certificate would require interval/directed rounding or a formal error analysis. The unknown fitted trading kernel is outside this known softmax-family certificate.
\clearpage
\section{The controlled walker and the scope of a formal QVI}
\subsection{Jump inventory and a diffusion approximation}
For a one-product continuous-time auxiliary model, let $N^+$ count customer SELL fills and $N^-$ customer BUY fills, with positive sizes $z_+,z_-$. Then
\begin{equation}
 \dd Q_t=z_+\dd N_t^+-z_-\dd N_t^-+\dd H_t,
\end{equation}
where $H$ is signed cumulative exchange trading. Quote choices affect the conditional rates $\lambda_+(q,y,\delta)$ and $\lambda_-(q,y,\delta)$. The public state $y$ can include prices, regime beliefs, and time. Under the additional independent-counting approximation, infinitesimal inventory drift is $z_+\lambda_+-z_-\lambda_-$ and variance rate is $z_+^2\lambda_++z_-^2\lambda_-$. A small-jump diffusion would therefore have coefficient
\begin{equation}
 D(q,y,\delta)=\tfrac12[z_+^2\lambda_++z_-^2\lambda_-].
\end{equation}
This coefficient describes inventory motion. Price volatility remains a separate source of wealth risk. Correlated batch fills add covariance terms, and rare large RFQs can invalidate the small-jump approximation precisely near inventory limits.

If interventions arrive with rate $r(q,y)$ and take inventory to target $T(q,y)$, a simplified inventory/market generator is
\begin{align}
 \mathcal L^{\delta,r}f(q,y)={}&\mathcal L^{\rm market}f(q,y)
 +\lambda_+[f(q+z_+,y)-f(q,y)]\\
 &+\lambda_-[f(q-z_-,y)-f(q,y)]
 +r(q,y)[f(T(q,y),y)-f(q,y)].
\end{align}
A truly joint kernel must change $y$ when a fill reveals information or a trade changes prices. The expression above fixes $y$ at those jumps only as an explicit simplifying assumption. Deterministic batch deadlines require event substeps rather than this continuous-time rate model.

\subsection{Probability mass and partial-state resetting}
For an inventory density conditional on unchanged $y$, the reset contribution is
\begin{equation}
 -r(q,y)p(q,y,t)
 +\int r(\tilde q,y)p(\tilde q,y,t)
       \delta(q-T(\tilde q,y))\dd\tilde q.
\end{equation}
Integrating over $q$ cancels sink and source, provided the integrals exist and the target remains in the model domain. For a full reset $T=0$, the source is concentrated at zero. For a partial linear target $T=\eta\tilde q$, it is a pushforward of the removed mass. Only the inventory component is moved. Elapsed time, accumulated losses, public prices, and information do not restart. A financial full-state kernel must also apply the cash transaction and any actual market-state change.

\subsection{An impulse operator and missing verification premises}
For full state $(t,c,q,s,y)$ and nonzero feasible exchange trades $u\in\mathcal U$, define
\begin{equation}
 \mathcal MU=\sup_{u\in\mathcal U}\E\left[
 U(t,c-(Mu)^\top\bar p-C_{\rm fee},q+u,s',y')\right].
\end{equation}
Fees appear in the post-trade cash once, not again as an outside deduction. The no-action choice belongs to continuation; if the nonzero intervention set is empty, its supremum is $-\infty$. Under cash-additive value $U=c+(Mq)^\top s+v$, reduce the operator by the marked execution correction derived in S2. In the no-impact reference-execution case this becomes $\sup_u[v(t,q+u,s,y)-C_{\rm fee}(u)]$.

The formal auxiliary QVI is
\begin{equation}
 \max\left\{\partial_tv+\sup_\delta[\mathcal L^\delta v+g^\delta],
              \mathcal Mv-v\right\}=0.
\end{equation}
The regular generator excludes the impulse term so it is not counted twice. Mixed regular/impulse market-making formulations are established prior art \citep{guilbaud2013}; Brownian inventory band verification is treated in broader models by \citet{dai2013}. Stating this equation is not proving its verification for an RFQ market.

A verification argument must specify admissible adapted controls, feasible execution times, integrability of wealth and costs, a no-impulse-accumulation condition or a justified singular-control alternative, terminal and boundary compatibility, regularity or a viscosity framework, and the comparison/supermartingale argument linking a candidate solution to actual control value. Finite-state induction supplies none of the missing continuous analytic conditions. An approximation sequence would further need a convergence theorem. These questions remain outside the restricted finite results proved here.

\clearpage
\clearpage
\section{The executed approximate continuation algorithm}
This section specifies the executed R2B continuation in the study's zero-drift, zero-adverse-selection configuration. The controller applies it separately to each product. Let $m$ be its multiplier, $b$ its current public terminal basis, $\lambda$ the selected risk coefficient, and $C(z-q)$ the actual rounded-quantity exchange fee. Let $a(z)$ be the conventional B4 target at inventory $z$, evaluated using the \emph{current} public prices, basis, and remaining-time input. Feasible targets obey the common rectangle and lot grid.

For a tick-rounded signed quote margin $e$, the assumed fill probability is
\begin{equation}
 p(e)=\min\{1,\max\{0,0.25\exp[-12(e-e_0)]\}\},
\end{equation}
with a numerical exponent cap and $e_0$ the selected base edge. This specified policy model supplies the continuation's fill probabilities. The controller admits the current observed batch sequentially while reserving every possible fill subset. For each admitted order $j$, with side $d_j$, size $z_j$, and margin $e_j$, its surrogate Bernoulli branches add inventory $-d_jz_j$ and reward $mz_je_j$ with probability $p(e_j)$, or zero with probability $1-p(e_j)$. Enumeration merges equal net inventory changes while retaining probability and probability-weighted spread. The continuation uses independent Bernoulli branches; the engine executes the original matching rule.

The depth is $d=\min(3,R)$, with $R$ remaining RFQ intervals. Beyond the modelled depth, no additional customer revenue is credited. With $\Delta=5$ seconds and $\delta=\Delta/10$, the frozen-position terminal tail is
\begin{equation}
 \widetilde V_0(z)=mbz-\lambda z^2(R-d)\Delta-\operatorname{breach}(z).
\end{equation}
Here $\operatorname{breach}$ is a value-model term, distinct from an actual booked penalty; admitted future branches and feasible candidates remain within the private rectangle. The model's public basis is frozen throughout this continuation. For each further modelled interval, first move to the baseline target $a(z)$ and pay its fee. The future event has size four rounded to a valid lot, BUY/SELL weights $1/2$, and side-specific probability $\min\{0.95,1.5p(e)\}/2$ when its resulting position is feasible. The residual probability is no fill. Denote these three possible branches by weights $w_\nu$, positions $z'_\nu$, and spread rewards $r_\nu$. Then
\begin{align}
 \widetilde V_h(z)={}&-C(a(z)-z)-\operatorname{breach}(z)\\
 &+\sum_\nu w_\nu\left[r_\nu-\lambda\{a(z)^2(\Delta-\delta)+(z'_\nu)^2\delta\}
                         +\widetilde V_{h-1}(z'_\nu)\right].
\end{align}
The split holding times represent the declared fill/last-tick clock. Memoisation on lot-grid inventory and remaining depth makes the recursion computationally tractable. The current-time baseline target and one-event future law define its approximation of subsequent batches.

For a candidate post-exchange inventory $z$, let current-batch outcomes be $(p_\nu,\xi_\nu,r_\nu)$, with $\xi$ its inventory change. If $\Delta_0$ is time to the current deadline and $\delta_0=\min(\delta,\Delta_0)$, the candidate surrogate is
\begin{align}
 \widetilde Q(q,z)={}&-C(z-q)-\operatorname{breach}(z)\\
 &+\sum_\nu p_\nu\left[r_\nu-\lambda\{z^2(\Delta_0-\delta_0)
                       +(z+\xi_\nu)^2\delta_0\}
                       +\widetilde V_{d-1}(z+\xi_\nu)\right].
\end{align}
Candidate prices, admissions, probabilities, and costs are recomputed after actual lot/tick rounding. The candidate set contains the conventional target, current inventory, zero, and quarter/half/three-quarter current inventory. R2B replaces the conventional candidate when its computed advantage exceeds 0.002 currency units. The margin supplies empirical hysteresis, while unsupported enumeration sizes or states trigger the conventional fallback. In the final hedge window, the controller compares actual fees, terminal residual, and a stated last-tick risk preference. It retains inventory when settlement is preferable to liquidation.

Primary selection gives $\lambda=0$ for both policies. Their different holdings and PnL therefore arise from candidate ranking, capacity, and assumed customer continuation under a common risk coefficient. The experiment evaluates these decisions against the engine's realised batches, competition, prices, and information. The exact finite Bellman model provides the analytical reference; the executed continuation is the specified computational approximation evaluated in the empirical comparison.

\section{Synthetic generator and event contract for the attribution study}
\subsection{Price laws and terminal rules}
Each independent path starts at $A_0=100$, basis $h_0=0$, and $B_0=200$. For update $j=0,\ldots,122$, with independent standard-normal primitive streams $Z^A_j,Z^h_j$, generate
\begin{align}
 A_{j+1}&=A_j\exp\{-\tfrac12\sigma_{\log}^2+\sigma_{\log}Z^A_j\},
 &\sigma_{\log}&=(\sigma_A/100)\sqrt{0.5},\\
 h_{j+1}&=\rho_jh_j+\sigma_{h,j}Z^h_j,
 &B_{j+1}&=2A_{j+1}+h_{j+1}.
\end{align}
The public basis used by the controllers is $2A-B=-h$, so the sign of $h$ in this generator is the opposite of the anticipated settlement gain per B unit. Controllers receive current and past observations. A nonfinite or nonpositive generated product price stops the study and preserves the failing tape, maintaining an unfiltered record of generated paths.

\begin{table}[htbp]\centering\small
\begin{tabular}{clrrl}\toprule
Scenario & Law & $\sigma_A$ & $\sigma_h$ & $\rho$ or modification\\\midrule
0 & Regular AR & 0.08 & 0.03 & 0.75\\
1 & Regular AR & 0.20 & 0.06 & 0.90\\
2 & Regular AR & 0.35 & 0.10 & 0.95\\
3 & Regular AR & 0.12 & 0.18 & 0.98\\
4 & Random-walk basis & 0.20 & 0.10 & 1.00\\
5 & Alternating basis & 0.20 & 0.10 & $-0.35$\\
6 & Regime/burst basis & 0.20 & 0.10 & 0.95/0.20 every 30 updates\\
7 & LAST\_PRICE control & 0.20 & 0.10 & 1.00\\\bottomrule
\end{tabular}
\caption{The eight predeclared equal-weight laws. Scenario 6 multiplies basis volatility by six at every twentieth update. Scenario 7 changes settlement to last price for both products. Fresh paths do not make these known structures an out-of-distribution market sample.}
\end{table}

In scenarios 0--6, A settles to its last price and B to twice that A price. In scenario 7 both settle to their respective last prices, and the controller's terminal-basis coefficients are removed. The study uses unit multipliers. The general ledger identities also support positive nonunit multipliers, which are covered by separate accounting tests.

The engine configuration has 12 intervals of five seconds, ten price ticks per interval, three RFQs per interval, and a two-second final hedge window. Customer quantities are drawn from $\{2,4,10\}$ and the engine's customer-limit offsets from $(0.03,0.30)$. A has public long/short bounds 50, per-unit fee 0.01, and breach-penalty rate 1. B has bounds 25, fee 0.02, and penalty rate 2. The engine's tick/lot rounding, matching eligibility, tie choice, fee posting, and penalty timing are used directly, with the verified rejection rule in S4. Customer principal and settlement follow the ledger equations above. The smaller private rectangles change dealer admission and candidate actions, not the engine contract or realised customer quantities.

\subsection{Held-out opponent structures}
There are two opponent dealers in each session. For the size-dependent family, an order-specific uniform primitive $U$ gives quote edge $0.02+0.06U$ when RFQ quantity is at least four, and $0.08+0.16U$ otherwise. The fair midpoint is the current public price. For the public-basis family, the edge is $0.025+0.14U$ and the fair midpoint is shifted by $0.30(2A-B)$ for B, with no shift for A. The customer BUY quote is fair plus edge; customer SELL is fair minus edge. Quotes use the engine's side-aware tick rounding.

Both families use public RFQ, product, and price information with order-keyed randomness. Their quote rules remain fixed throughout evaluation, and their hedge actions are empty. Holding these families out from parameter selection tests controller transfer to two specified competition structures.

\subsection{Primitive coupling and independence}
Seeds are derived from a full SHA-256 digest of study namespace, phase, scenario, path, and named stream. Factor and basis innovations have separate streams; customer generation and each opponent family have separate identities. At an RFQ deadline the original engine chooses uniformly from eligible winning ties. A wrapper preserves that marginal rule but keys its random choice to interval/RFQ identity, checks eligible-list order/count, and avoids dependence on the number of earlier policy draws. Different candidate sets may still produce different winners.

All controller/package/rectangle/mode cells on a path share primitive customer and public-price tapes. The two opponent families are paired repeats within that path. Generated paths are the independent statistical units under the pseudorandom-stream assumption; policy sessions, RFQs, trades, and callbacks remain observations within those units. Stream-key collisions are checked before final generation.

\section{Selection, planning, and all retained result labels}
\subsection{Pre-final choices}
The protocol fixes equal tuning, validation nominations, within-stratum planning, and final inference. Each controller/configuration receives the same bounded search of 24 distributed packages and twelve tuning cases per candidate. Four configurations cross wider/tighter rectangles with fixed/inventory quote-price modes. Both controller nominations pass through validation before the shared B4-selected and R2B-selected packages are fixed. Selection is completed before final outcomes are generated.

The four selected package pairs are reported below. The B4 and R2B selector labels coincide within every configuration. Wider fixed and inventory prices also coincide because their selected inventory skew is zero. Tight fixed and inventory settings differ in forecast weight as well as mode, so a cross-mode comparison is not an isolated skew effect.

\begin{table}[htbp]\centering\small
\begin{tabular}{llrrrrrr}\toprule
Envelope & Quotes & Edge & Skew & Forecast & Risk multiplier & Band & Target\\\midrule
tight & fixed & 0.12 & 0.005 & 0.25 & 2.0 & 0.60 & 0.00\\
tight & inventory & 0.12 & 0.005 & 0.50 & 2.0 & 0.60 & 0.00\\
wide & fixed & 0.16 & 0.000 & 0.50 & 0.0 & 0.10 & 0.50\\
wide & inventory & 0.16 & 0.000 & 0.50 & 0.0 & 0.10 & 0.50\\
\bottomrule\end{tabular}
\caption{Validation-selected packages fixed before final execution. Both selection labels choose identical settings within each configuration.}\end{table}

The effective pilot variance is 289.1408325; the planned required independent count is 2,271, rounded to \FinalPaths{} equal-stratum paths. The lower bound is 1,024 and the cap 4,096. Pilot variance determines the final sample size under the declared planning alternative. The primary comparison fixes one materiality threshold, one package/mode/rectangle, and one path-level confidence calculation.

\subsection{Complete labelled tables}
Each of the sixteen retained policy labels has 4,544 sessions: 284 paths per scenario times eight scenarios times two opponent families. The total is \FinalSessions{}. Retaining the declared duplicate labels makes the selection design transparent. These labels represent six unique economic policy cells and three distinct controller differences, all sharing the same \FinalPaths{} independent path units.

\begin{longtable}{llllrrr}\toprule
Controller & Package label & Envelope & Quotes & Mean & 5\% quantile & Fills\\\midrule\endhead
B4 & B4 & tight & fixed & 4.9811 & -14.7660 & 2.712\\
B4 & B4 & tight & inventory & 5.0143 & -14.3840 & 3.310\\
B4 & B4 & wide & fixed & 8.3337 & -40.8498 & 1.114\\
B4 & B4 & wide & inventory & 8.3337 & -40.8498 & 1.114\\
B4 & R2B & tight & fixed & 4.9811 & -14.7660 & 2.712\\
B4 & R2B & tight & inventory & 5.0143 & -14.3840 & 3.310\\
B4 & R2B & wide & fixed & 8.3337 & -40.8498 & 1.114\\
B4 & R2B & wide & inventory & 8.3337 & -40.8498 & 1.114\\
R2B & B4 & tight & fixed & 3.6186 & -9.3926 & 3.066\\
R2B & B4 & tight & inventory & 3.8249 & -10.7856 & 3.552\\
R2B & B4 & wide & fixed & 6.8864 & -31.2993 & 1.739\\
R2B & B4 & wide & inventory & 6.8864 & -31.2993 & 1.739\\
R2B & R2B & tight & fixed & 3.6186 & -9.3926 & 3.066\\
R2B & R2B & tight & inventory & 3.8249 & -10.7856 & 3.552\\
R2B & R2B & wide & fixed & 6.8864 & -31.2993 & 1.739\\
R2B & R2B & wide & inventory & 6.8864 & -31.2993 & 1.739\\
\bottomrule\caption{Complete final policy cells, retaining every scheduled label. Each cell contains two opponent sessions per independent path. Identical rows document the package selections and zero-skew quote modes.}\end{longtable}

\begin{longtable}{lllrr}\toprule
Package label & Envelope & Quotes & Paired mean gap & 95\% path interval\\\midrule\endhead
B4 & tight & fixed & -1.3626 & [-1.7368, -0.9903]\\
B4 & tight & inventory & -1.1894 & [-1.5169, -0.8560]\\
B4 (primary) & wide & fixed & -1.4474 & [-2.2133, -0.6791]\\
B4 & wide & inventory & -1.4474 & [-2.2233, -0.6903]\\
R2B & tight & fixed & -1.3626 & [-1.7477, -0.9890]\\
R2B & tight & inventory & -1.1894 & [-1.5144, -0.8625]\\
R2B & wide & fixed & -1.4474 & [-2.2398, -0.6615]\\
R2B & wide & inventory & -1.4474 & [-2.2265, -0.6844]\\
\bottomrule\caption{Complete labelled contrasts. B4/wide/fixed is the predeclared primary; the other rows describe secondary comparisons. Repeated economic contrasts retain their original bootstrap simulation seeds.}\end{longtable}

The B4-selected, wider-rectangle, fixed-price row is the sole confirmatory interval. Secondary intervals describe the other configurations individually, without simultaneous or multiplicity-adjusted coverage. Identical economic contrasts can have slightly different endpoints because their bootstrap seeds differ. Fifth percentiles describe session outcomes; path-level inference retains dependence between the two opponent repeats.

\section{Independent economic replay and numerical validation}
A separately coded raw-output audit checked every final session and reproduced the pre-final choices and primary inference. It verified \FinalSessions{} sessions, \FinalPaths{} independent paths, 489,100 own trades, 2,617,344 final RFQ records, and 33,374,978 risk-trace arithmetic checks. The 101 sealed source files matched the declaration. The maximum cash replay discrepancy was $8.74\times10^{-11}$ currency units; inventory and reported component differences were zero at the recorded precision. No path was excluded or rerolled.

The replay reconstructs trade signs, principal, fees, final positions, settlement, notional, customer counts, and marked-wealth components from raw own trades and actual public price innovations. It checks cash after each trade, final terminal wealth, the full accounting decomposition, quote formulas when both policies are live, possible live-customer subsets, and pending execution outcomes. Exposure metrics use positions at actual innovation times. The audit independently reconstructs selection, within-stratum variance, sample-size rounding, and the frozen bootstrap result. A 32-session prefix agrees economically under sequential and 12-worker execution and supplies zero new independent samples.

The audit uses the previously verified independent ledger routine and reconstructs reservation and pending-order arithmetic from archived participant traces. Its role is to establish numerical reproducibility and agreement between recorded trading events, cash, inventory, capacity calculations, and reported results. The scope of this validation is summarised below.

The current code checkpoint passes 486 unit/integration cases, comprising 251 general cases and 235 engine-backed cases, under Python 3.11.15 and NumPy 2.3.5 on Linux. This count identifies the tested checkpoint. Main final execution took 937.5 seconds on twelve workers, and the independent full audit took 465.0 seconds. These wall times describe the complete research study and audit.

The standalone analytic checker additionally verifies 510 deterministic Brownian/Green-function/Taylor examples; its maximum scaled discrepancy is about $1.1\times10^{-15}$. These checks independently assess algebra and implementation consistency across the declared analytic examples.

\section{Historical cohorts and the development of the benchmark}
The cohorts below document the progression from early resetting rules to the current controlled comparison. Each uses its own paths, policy packages, or kernel and is reported separately from the \FinalPaths{} new independent units.

\begin{longtable}{>{\raggedright\arraybackslash}p{.26\textwidth}>{\raggedright\arraybackslash}p{.66\textwidth}}\toprule
Separate cohort & Main finding and limitation\\\midrule\endhead
Early fixed-policy foundation & Several reset rules underperformed inventory-only quotation after fees. Small smoke studies were not powered tail comparisons.\\
Earlier R2 implementation & 42,624 sessions on 2,664 paths: mean monetary PnL about $-0.116$, versus $+3.083$ for the selected conventional factor baseline. Customer participation was very low; this was a failed performance gate.\\
Quote-update diagnostic & 800 sessions on 200 paths: ordinary conventional quotes averaged 2.4612 versus $-29.3863$ with frozen updates; quote age increased from about 0.515 to 4.039. This isolates a stale-quote mechanism for that intervention, not every later controller's failure.\\
Batch-boundary reset comparison & 45,184 sessions on 2,824 paths: improvement 2.1346 with interval [1.4868, 2.7741] against a zero-centred comparator. Predictable settlement basis was an important omitted conventional opportunity.\\
Earlier complete-policy comparison & 53,248 sessions on 2,048 paths: R2B mean 26.8003 versus B4 20.5547; difference 6.2456 with interval [3.7343, 8.6708]. Packages differed in forecasts and risk; fifth percentiles were $-89.6508$ and $-43.0385$. The result did not isolate resetting.\\
Earlier matched ablations & Same-package and fixed-price contrasts were respectively $-5.5786$ and $-6.5499$. Those opened data were diagnostic, not fresh confirmation after redesign.\\
Fresh parameter-transfer factorial & 2,048 sessions on 256 paths: B4 with the reset package earned 33.0907 versus R2B 33.0042, a same-package gap of $-0.0865$ with interval [$-3.8606$, 3.7286]. B4's package-transfer gain was 13.5410. Neither a material reset benefit nor practical equivalence was established.\\\bottomrule
\caption{Retained historical evidence. Changing comparators, packages, seeds, and exposure changes the question; numerical improvements in one row do not certify the mechanism in another.}
\end{longtable}

The strongest positive historical whole-policy contrast combined intervention choice with a more favourable parameter package and more severe descriptive downside. The fresh factorial showed that the conventional controller could obtain the gain from that package. The present prospective experiment controls these choices further through a shared private exposure envelope and fixed primary quote-price rule. It measures the resulting R2B substitution directly: lower mean PnL together with lower realised exposure.

\section{Fill calibration and response diagnostics}
\subsection{One final RFQ observation and the proper target}
Let $Y_o=\one\{\text{winning and eligible}\}$. The fill probability combines winning against competitors with satisfying the customer rule. A losing quote may be ineligible, worse than a competitor, or an eligible tied quote that lost. Estimation therefore targets the observed joint outcome. Each final acknowledged RFQ quote supplies one observation, regardless of the number of callbacks.

For predicted probability $\widehat p_o$, the Brier loss is
\begin{equation}
 \frac1n\sum_{o=1}^n(\widehat p_o-Y_o)^2.
\end{equation}
It is a proper probability score \citep{brier1950,gneiting2007}. Evaluation specifies the population and support, and checks calibration by bins, product, side, RFQ size, public state, and quote distance with dependence-preserving uncertainty. Features use information available at quote time.

A controlled assigned-mixture calibration used 1,220 engine executions and 1,060 independent primitive sessions. Its held-out model Brier loss was 0.0932347 versus 0.2208707 for a constant predictor; the 400-session paired validation interval for the difference was [$-0.1301635$, $-0.1251073$]. Primitive sessions remain the independent units when intervention arms are paired or reused. The fitted model substantially improves probability prediction within this controlled family.

Earlier pooled, monotone, and logistic estimates and price-markout transfer fell short of their validation criteria in other synthetic domains. Reporting both outcomes identifies where estimation worked and where it required further development. RFQ competition and eligibility require RFQ outcome data in addition to price histories. Conditional post-fill models use quote-time features and reserve subsequent returns for response labels.

\subsection{Response versus direct adaptation}
Within a controlled finite family, analytic/tangent response, finite differences, paired interventions, and direct refitting can be compared with identical permitted data. The tangent/direct-refit discrepancy was at numerical precision, about $3.6\times10^{-15}$, demonstrating agreement between these calculations. The comparison identified no incremental performance gain from response over direct adaptation, so R3 remains disabled. Response calculations treat deterministic targets, zero versus positive reset rates, deterministic cash paths, tick thresholds, and policy switches according to their support and smoothness conditions.

The finite uniform Taylor proof uses stated derivative envelopes for a known model family. Its response-truncation bound is combined with separately justified estimation, payoff, numerical, and sampling error components. A common primitive history and parameter-dependent payoff provide the appropriate comparison when full cash-state path densities have incompatible supports.

\paragraph{Limitations.}
The benchmark evaluates eight specified synthetic price laws and two fixed, nonhedging opponent families. Fresh paths test the declared distribution; extrapolation to strategic competition, arbitrary products, or real markets requires additional evidence. The 24-package search is bounded, and common inventory constraints leave realised exposure and variance free to differ. Reported fifth percentiles are descriptive outcomes rather than powered tail comparisons.

The continuation uses a supplied fill law, independent surrogate branches, a frozen public basis, and a truncated future horizon. This law is not an identified winning-and-eligibility model for the executed opponents. An exact oracle for the complete executed kernel and uniform model-error bounds would be required to extend the finite baseline-improvement guarantee to the executed surrogate. Empirical hysteresis and fitted standard errors have separate roles from simultaneous error certificates. Controlled-family calibration does not settle transfer to other opponents or conditional markouts.

The audit establishes internal numerical reproducibility using an independent ledger routine and archived participant traces. A full exchange-action reconstruction, exhaustive asynchronous fault analysis, external peer review, and validation for an external execution service remain separate tasks. Whole-study runtime describes research execution rather than production callback performance. The interactive demonstration is an educational simulator; it neither places live trades nor adds observations to the benchmark. The finite proofs, numerical checks, and empirical comparisons address distinct questions under their respective assumptions.

\clearpage
\section{Extended control framework and analytical results}
\label{sec:extended-framework}
\subsection{State, information, and the meaning of a reset}
\subsubsection{A causal state}
There are $n$ products. Let $q_t\in\R^n$ be physical inventory, $c_t$ cash, $s_t\in\R^n$ public reference prices, and $M=\diag(m_1,\ldots,m_n)$ positive contract multipliers. An RFQ $o$ has product $i_o$, quantity $z_o>0$, customer side $d_o$, and deadline. We use $d_o=+1$ for a customer BUY and $d_o=-1$ for a customer SELL. Thus customer BUY means the dealer sells.

A sufficiently rich state is
\begin{equation}
 X_t=(t,c_t,q_t,s_t,y_t,\beta_t,\mathcal O_t,\mathcal Q_t,\mathcal H_t),
\end{equation}
where $y_t$ contains public features, $\beta_t$ a belief over latent conditions, $\mathcal O_t$ active RFQs, $\mathcal Q_t$ acknowledged and possibly live quotes, and $\mathcal H_t$ pending exchange actions. Actions use only information already delivered to the dealer. Hidden customer limits, latent informed flags, future innovations, and inaccessible rival state are excluded.

The state is sufficient when the conditional law of future observations depends on the past through these variables. Public features, beliefs, and pending events retain information about future customer flow that inventory and cash alone can miss. State compression therefore requires either a sufficiency argument for the specified model or an explicit approximation.

\subsubsection{Customer accounting}
If our quote $p_o$ wins and is eligible, let $F_o=1$; otherwise let $F_o=0$. The actual updates are
\begin{equation}\label{eq:customer}
 \Delta q_o=-d_oz_oF_oe_{i_o},\qquad
 \Delta c_o=d_om_{i_o}z_op_oF_o.
\end{equation}
For marked wealth $W_t=c_t+(Mq_t)^\top s_t$, a fill at unchanged reference price gives
\begin{equation}\label{eq:spread}
 \Delta W_o=m_{i_o}z_o\delta_oF_o,\qquad
 \delta_o=d_o(p_o-s_{i_o}^{\rm match}).
\end{equation}
A positive signed edge increases marked wealth at matching. Subsequent price moves, hedging fees, penalties, and terminal settlement determine the fill's complete monetary contribution.

For a customer BUY, the dealer becomes shorter. If the price subsequently rises, the new position loses. A conditional signed markout is
\begin{equation}
 a_o(p,h)=d_o\E[s_{i_o,t+h}-s_{i_o,t}\mid F_o=1,p,\mathcal F_t^{\rm obs}],
\end{equation}
with $t$ the matching time. The expected contribution of the newly filled quantity over that horizon is $m_{i_o}z_o(\delta_o-a_o)$. A quote-time decision must integrate matching-price uncertainty using only quote-time information. It cannot use a feature observed later at matching.

\subsubsection{Exchange accounting}
Let $u=q'-q$ be a signed exchange trade, positive for a dealer purchase. At actual average execution prices $\bar p^{\rm ex}(u)$ and nonnegative fee $C_{\rm fee}(u)$,
\begin{equation}\label{eq:reset}
 q'=q+u,\qquad
 c'=c-(Mu)^\top\bar p^{\rm ex}(u)-C_{\rm fee}(u).
\end{equation}
If the reference changes from $s$ to $s'$ during execution, then
\begin{equation}\label{eq:wealthchange}
 W'-W=-(Mu)^\top(\bar p^{\rm ex}-s)-C_{\rm fee}(u)
 +(M(q+u))^\top(s'-s).
\end{equation}
The first term is execution edge or slippage, the second is fees, and the third is the mark on the remaining position. An impact-induced favourable mark cannot be counted as permanent profit while ignoring subsequent relaxation.

\begin{proposition}[Losses survive a reset]
At unchanged prices and execution at the reference, a reset changes marked wealth by exactly $-C_{\rm fee}(u)$.
\end{proposition}
\begin{proof}
Insert $s'=s$ and $\bar p^{\rm ex}=s$ in \cref{eq:wealthchange}. The cash principal paid or received cancels the corresponding change in the marked inventory asset.
\end{proof}
The intervention changes future exposure, not the past. An algorithm that assigns inventory to zero without the cash transaction violates \cref{eq:reset}.

\subsection{Settlement, risk preferences, and a useful negative control}
\subsubsection{Terminal wealth}
Let $\mathcal S(s_T)$ be the specified settlement vector. With zero initial inventory, monetary PnL is
\begin{equation}\label{eq:terminal}
 \Pi_T=c_T+(Mq_T)^\top\mathcal S(s_T)-c_0.
\end{equation}
If initial inventory is nonzero, performance should instead subtract initial marked wealth. Otherwise an initially donated share can appear as trading profit even at a constant price. Under reference-price value reduction, the terminal residual is
\begin{equation}\label{eq:residual}
 f_T(q,s)=(Mq)^\top[\mathcal S(s)-s].
\end{equation}
No forced liquidation is added unless required or chosen optimally under the actual terminal rule. A retained position may be valuable, and paying a final exchange fee can be worse than settlement.

For affine settlement $\mathcal S=a+L\zeta$, exposure to root settlements $\zeta$ is $L^\top Mq$. Formula dependencies are resolved as a directed acyclic graph. Missing references, cycles, or invalid multipliers cannot be interpreted as zero exposure. Exact final relations also do not imply identical intraday prices or negligible risk before settlement.

\subsubsection{Money and design preferences}
A risk penalty can make a controller less willing to hold inventory. For conditional covariance rate $\Sigma_t$ of price changes, one choice is
\begin{equation}
 \ell_t(q)=\frac\gamma2(Mq)^\top\Sigma_t(Mq),\qquad
 J(\pi)=\E_\pi\left[\Pi_T-\int_0^T\ell_t(q_t)\dd t\right].
\end{equation}
The coefficient $\gamma$ converts a variance-like exposure into a monetary preference. We distinguish this control preference from cash accounting by reporting raw PnL, fees, exposure, and downside separately. The primary comparison uses raw monetary PnL; policies may use risk preferences internally.

\begin{proposition}[No expected gain from resetting alone]\label{prop:nofree}
Suppose prices are square-integrable martingales in the dealer's information filtration; inventory is predictable and bounded; the horizon is finite; exchange trades execute at the reference without impact; settlement equals that reference; there is no customer spread revenue; fees are integrable and nonnegative; and initial marked wealth is subtracted. Then any admissible self-financing hedge/reset policy has expected wealth gain equal to minus expected fees.
\end{proposition}
\begin{proof}
Self-financing gives
\begin{equation}
 W_T-W_0=\int_0^T(Mq_{t-})^\top\dd s_t-C_T.
\end{equation}
Bounded predictable inventory and the martingale integrability assumptions make the stochastic integral mean zero. Taking expectations yields $\E[W_T-W_0]=-\E C_T\le0$.
\end{proof}
The proposition identifies the economic channels through which resetting can matter: risk reduction, nonlinear penalties, restored quotation capacity, and informative expected returns. In the stated martingale setting, expected gains from trading are zero before fees. A predictable settlement basis supplies a separate return channel outside that setting.

\subsection{Quotes, acknowledgement, and shared capacity}
\subsubsection{One RFQ, one final outcome}
Quotes can be replaced before a deadline. The matching rule uses the latest acknowledged quote. Explicit withdrawal differs from omission when omission preserves a live quote. An older quote may remain live while a replacement or withdrawal is awaiting confirmation. These distinctions affect both economic exposure and capacity.

For estimation, an RFQ contributes one final observation for a treatment arm: its final acknowledged quote, matching context, and outcome. Repeated callbacks are not repeated customer decisions. Ten replacements followed by one fill provide one realised RFQ outcome, not ten independent samples.

\subsubsection{Conservative all-subset reservation}
For one product, suppose confirmed inventory is $q$ and allowed holdings are $[-L_-,L_+]$. Let all possibly live customer-BUY quantities sum to $Z_B$ and all possibly live customer-SELL quantities sum to $Z_S$. Any subset of these fills produces inventory within
\begin{equation}
 [q-Z_B,\ q+Z_S].
\end{equation}
Therefore $q-Z_B\ge-L_-$ and $q+Z_S\le L_+$ are sufficient to reserve every possible subset. This requires no independence assumption. Opposite-side RFQs cannot be netted as guaranteed offsets because only one side may fill.

Pending exchange actions require their feasible execution outcomes to be accounted for as well. A proposed hedge supplies no additional confirmed capacity. Customer fills themselves are not clipped or refused merely because an unexpected batch causes a breach. A limit mechanism that edits the realised fill would describe a different contract and hide risk.

\subsubsection{Why intervention timing mattered}
Freezing quotes can make a current-outcome calculation simpler while changing the economic strategy: prices move while the old offer remains fixed. A continuation model must not obtain a convenient fixed book by silently introducing stale prices. The intervention schedule is therefore part of the policy being compared.

The reconciled controller uses a batch boundary. Previous RFQ outcomes are resolved, actual cash and inventory are reconciled, and exchange executions are confirmed before new capacity is used. Quote updates then resume normally. Delaying new admission can still have an economic cost, which belongs in the measured outcomes.

\subsection{Finite-state control and baseline continuation values}
\subsubsection{An exact reference model}
Let $k=0,\ldots,H-1$ index decision opportunities, including separate quote, match, and hedge substeps when their order matters. On a finite sufficient state space, $P_k(x'\mid x,a)$ is a stochastic transition row and $g_k(x,a)$ the expected one-step reward. This joint model can include RFQ sizes, batch dependence, future prices, public outcomes, costs, and penalties. Independent Bernoulli fills are an extra modelling assumption.

For finite feasible action sets $\mathcal A_k(x)$, terminal reward $f_H$, and finite rewards, the Bellman recursion is
\begin{align}\label{eq:bellman}
 V_H(x)&=f_H(x),\
 Q_k(x,a)&=g_k(x,a)+\sum_{x'}P_k(x'\mid x,a)V_{k+1}(x'),\
 V_k(x)&=\max_{a\in\mathcal A_k(x)}Q_k(x,a).
\end{align}
Backward induction proves optimality in that exact finite model: a randomised action gives a convex combination of candidate values and cannot exceed their maximum for a fixed known kernel. This conclusion does not apply unchanged to strategic opponents whose response law changes with our policy, or to learning problems whose information state is omitted.

Complete policy and path enumeration independently check the dynamic program on tiny instances. Enlarging the feasible action set preserves every existing policy and therefore weakly increases the optimum of the same known model. These checks validate the finite reference construction; continuous-state convergence is a separate analytical question.

\subsubsection{One action followed by a baseline}
A strong baseline $b$ makes a smaller comparison possible. Define
\begin{equation}\label{eq:baselineQ}
 Q_k^b(x,a)=g_k(x,a)+\sum_{x'}P_k(x'\mid x,a)V_{k+1}^b(x').
\end{equation}
It means ``take $a$ now, then follow $b$.'' A partial-reset controller compares this quantity for no action, the conventional target, and other feasible partial targets. The continuation should value future offsetting customer flow, quote capacity, adverse selection, time remaining, later fees, and settlement. A frozen-position risk saving alone is not this continuation.

If a new policy chooses actions with $Q_k^b(x,a)\ge V_k^b(x)$ at every state and time, backward induction gives $V_k^{\rm new}(x)\ge V_k^b(x)$. This improvement result uses a common sufficient state, true kernel, feasible actions, and reward. The implemented comparator approximates the continuation values, so its action rankings and realised performance are evaluated experimentally.

\subsubsection{Cash reduction and double counting}
For cash-additive risk-neutral value $U=c+(Mq)^\top s+v$, an exchange trade's principal cancels inside the reduced value. At unchanged prices its reduced intervention contribution is $v(q+u)-C_{\rm fee}(u)$. Fees must be subtracted once. Likewise, a conditional price effect already present in $v$ must not be subtracted again as a separate adverse-selection markout. The cash-additive reduction is not automatically valid under nonlinear utility or financing constraints.

\subsection{A serious conventional comparator}
\subsubsection{Public settlement basis}
A zero-centred inventory band is an incomplete comparator when a public settlement relation creates a predictable basis. Write
\begin{equation}
 b_i=a_i+\sum_rL_{ir}s_r-s_i.
\end{equation}
Under the explicit premise that root prices are martingales over the remaining horizon, $m_ib_i$ is the expected terminal gain per physical unit bought at the current reference. This does not identify short-horizon markouts or customer fills.

The conventional basis band, labelled B4, maximises a frozen-position holding approximation
\begin{equation}\label{eq:B4}
 \mathcal J(z;q)=\sum_im_ib_iz_i-\lambda T\sum_iz_i^2
 -\sum_i C_i(z_i-q_i)-\sum_i\operatorname{breach}_i(z_i).
\end{equation}
Here $T$ is the declared remaining duration and $\lambda$ is a risk preference. Future RFQs and future interventions are absent from this approximation. A favourable public basis can justify opening exposure from zero, which B4 is allowed to do. A reduce-only version is a distinct ablation.

For one coordinate, write the concave part as $-\frac12h(z-a)^2-c|z-q|$ with $h>0$. Its unconstrained optimum is
\begin{equation}\label{eq:softtarget}
 z^*=\begin{cases}
 q,&|a-q|\le c/h,\\
 a-c/h,&a>q+c/h,\\
 a+c/h,&a<q-c/h.
 \end{cases}
\end{equation}
Clamping gives the continuous box-constrained optimum. This follows from the derivative on either side of the fee kink and the subgradient at $q$. For zero curvature the objective is linear away from that kink: choose a feasible endpoint only when the gain exceeds the fee, and retain inventory on a tie.

The implemented band adds a displacement threshold and a partial return toward the fee-aware target. Every target is rounded to the actual lot grid, and both fees and the objective are recomputed at the resulting inventory. This produces an executable discrete band policy from the continuous target.

\subsubsection{Factor alternative}
The factor version replaces $\sum z_i^2$ by
\begin{equation}\label{eq:factorpenalty}
 \sum_r\left(\sum_im_iL_{ir}z_i\right)^2+\eta\sum_i(m_iz_i)^2.
\end{equation}
Exact settlement loadings plus a chosen diagonal preference are not an estimated intraday covariance. Coordinate updates retain nontradable and unchanged positions in cross terms, enforce each individual limit, and stop after a finite sweep budget. The scalar and factor risk coefficients have different meanings; equal numerical coefficients need not imply equal economic risk aversion.

\subsection{Continuation-aware partial resetting}
The matched reset comparator R2B uses the scalar B4 target as both a candidate and its future baseline action. Candidate inventories include that target, current inventory, zero, and quarter/half/three-quarter current inventory. Both controllers can open exposure toward the same B4 target and use the same quote rule and public information. Their comparison focuses on the continuation-based choice among partial interventions.

Each candidate is feasible only after actual lot rounding and exchange rejection rules. The action comparison includes actual fees and an approximate future RFQ continuation. Assumed fills can offset the inventory, affect later quotation capacity, and change the terminal residual. Closing decisions include the B4 target and no action; there is no automatic liquidation.

R2B evaluates a truncated future horizon using current-time and current-basis estimates of later baseline decisions. A supplied law specifies future fills, sizes, and sides. This defines the surrogate used for action selection; the experiment measures how those choices translate into realised policy PnL. The scalar continuation and the factor objective in \cref{eq:factorpenalty} define separate comparisons, with factor B4 retained as an independent conventional competitor.

At each state the conceptual intervention comparison is
\begin{equation}\label{eq:resetcompare}
 \Delta(x,u)=Q^b(x,u)-Q^b(x,0),
\end{equation}
where $u=0$ means retaining current exposure. The conventional action must also remain available. Feasible interventions can be partial and state-dependent. Resetting to zero is one candidate, not a universal destination.

In continuous time an auxiliary impulse operator can be written
\begin{equation}
 (\mathcal Mv)(x)=\sup_{u\in\mathcal U(x)}\E[v(x^u)+\text{marked execution correction}],
\end{equation}
and a familiar formal quasi-variational inequality is
\begin{equation}
 \max\{\partial_tv+\sup_\delta(\mathcal L^\delta v+g^\delta),\ \mathcal Mv-v\}=0.
\end{equation}
This expression connects the model to existing mixed control theory \citep{guilbaud2013}. A general verification theorem would additionally require admissibility, integrability, no accumulation of impulses, boundary and terminal conditions, and an appropriate comparison argument. Those requirements are not supplied by the finite experiments.

\subsection{Brownian resetting: cost structure and boundary sensitivity}
\subsubsection{The inventory diffusion}
Consider the auxiliary model $\dd Q_t=\sqrt{2D}\dd W_t$ between full resets to zero. Inventory diffusion $D$ has units quantity$^2$/time; it is not traded-price volatility. Each reset costs $K+c|Q_{t-}|$, and holding cost accrues at rate $aQ_t^2$, with $D,a>0$, $K,c\ge0$, and $K+c>0$. The objective is long-run average cost. There is no customer spread revenue, settlement basis, deadline, delayed execution, price state, or market impact.

This benchmark is motivated by the stationary resetting construction of \citet{evans2011}; a broader review is \citet{evans2020}. Costs of reset displacement are themselves established research topics \citep{sunil2023}. Our calculations below are independent elementary diagnostics in explicitly restricted policy families.

For independent Poisson resets at rate $r>0$, stationarity gives
\begin{equation}
 p_r(q)=\frac12\sqrt{\frac rD}\exp\!\left(-\sqrt{\frac rD}|q|\right),\quad
 \E|Q|=\sqrt{D/r},\quad\E Q^2=2D/r.
\end{equation}
Average cost is
\begin{equation}\label{eq:poisson}
 g_P(r)=\frac{2aD}{r}+Kr+c\sqrt{Dr}.
\end{equation}
Its positive optimum solves $Kr^2+\frac12c\sqrt D\,r^{3/2}-2aD=0$. The left-hand side is strictly increasing from a negative value to infinity when at least one cost is positive.

\subsubsection{A state-dependent full-reset boundary}
Reset at the first exit from $(-b,b)$. The mean cycle length and accumulated squared inventory are
\begin{equation}
 \E_0\tau_b=\frac{b^2}{2D},\qquad
 \E_0\int_0^{\tau_b}Q_t^2\dd t=\frac{b^4}{12D}.
\end{equation}
Solving the corresponding second-order boundary equations and dividing expected cycle cost by expected cycle length yields
\begin{equation}\label{eq:boundary}
 g_B(b)=\frac{ab^2}{6}+\frac{2D(K+cb)}{b^2}.
\end{equation}
The unique positive minimiser solves
\begin{equation}\label{eq:root}
 F(b;D,a,K,c)=\frac{ab^4}{3}-2Dcb-4DK=0.
\end{equation}
For $c=0$ and $K>0$, the two restricted minima satisfy
\begin{equation}\label{eq:ratio}
 b_B^*=(12DK/a)^{1/4},\quad
 r_P^*=\sqrt{2aD/K},\quad
 \frac{g_B^*}{g_P^*}=\frac1{\sqrt6}.
\end{equation}
The ratio compares these two full-reset families. It is neither a trading improvement factor nor an optimum over partial impulse controls. Broader Brownian band-policy theory already exists \citep{dai2013}. With proportional cost alone, $K=0,c>0$, the corresponding ratio is $3^{-1/3}$, so \cref{eq:ratio} must not be extended outside its stated cost regime.

\fig{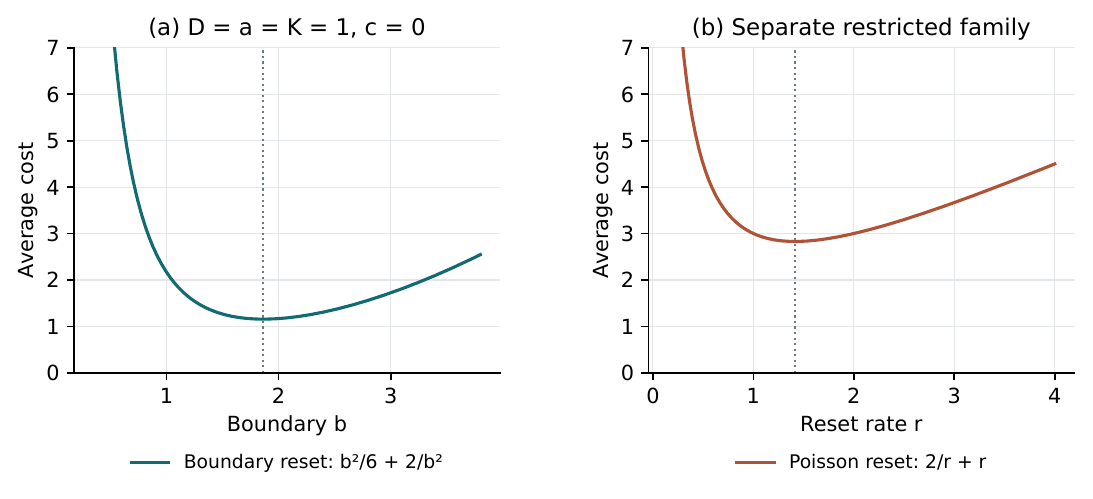}{1}{Analytic average-cost curves for Poisson and boundary-triggered full resetting. Panel labels give the model parameters; marked minima show the cost-minimising intervention intensity or boundary within each family.}

\subsubsection{Danger boundaries and sensitivity}
For Poisson resets, the mean time from zero to a dangerous inventory boundary $\{-L,L\}$ is
\begin{equation}
 \E_0T_L=\frac{\cosh(L\sqrt{r/D})-1}{r}
 \longrightarrow\frac{L^2}{2D}\quad(r\downarrow0).
\end{equation}
Every finite reset rate still permits eventual boundary hitting with probability one. Delaying danger is different from ensuring it never occurs.

Implicit differentiation of \cref{eq:root} gives, at its positive root,
\begin{equation}\label{eq:sensitivity}
 F_b=6Dc+\frac{16DK}{b}>0,\quad
 b_D=\frac{2cb+4K}{F_b},\quad b_a=-\frac{b^4}{3F_b},\quad
 b_K=\frac{4D}{F_b},\quad b_c=\frac{2Db}{F_b}.
\end{equation}
These derivatives concern inventory diffusion and holding-cost preference. They should not be interpreted by substituting an observed asset-price volatility for $D$.

If a boundary update uses a first-order Taylor approximation and the boundary Hessian is bounded by $B$ in fixed dimensionless coordinates, its boundary error is at most $B\|\Delta\|^2/2$. If cost curvature is bounded by $L$ between candidate and new optimum, stationarity at the optimum gives local family-cost regret at most $LB^2\|\Delta\|^4/8$. A quantity grid with spacing $h_q$ changes this to
\begin{equation}
 \frac L2\left(\frac B2\norm\Delta^2+\frac{h_q}2\right)^2.
\end{equation}
This is local deterministic approximation under smoothness, an interior optimum, and small perturbations. Quantisation, estimation error, or a policy switch can dominate it.
\subsection{Response analysis for adaptive inventory control}
\subsubsection{Forward trajectory response}
Let $\theta$ parameterise a declared probability law on a common primitive history $\omega$, and let $F_\theta(\omega)$ be its payoff. With common support, a differentiable density, and a valid differentiation-under-expectation condition,
\begin{equation}\label{eq:response}
 \partial_\theta\E_\theta[F_\theta]
 =\E_\theta[\partial_\theta F_\theta+F_\theta S_\theta],\qquad
 S_\theta=\partial_\theta\log p_\theta(\omega).
\end{equation}
The explicit payoff derivative is essential. A changed fee, quote cash amount, or settlement rule changes the payoff even when the primitive outcome record is held fixed. Omitting that term differentiates a different problem.

For discrete transitions, the score includes the initial-law derivative when applicable and the sum of transition log derivatives. For a continuous-time Markov jump process with rates $k_\theta(x,y)$ and escape rate $\lambda_\theta(x)=\sum_yk_\theta(x,y)$,
\begin{equation}\label{eq:escaperate}
 S_\theta=\partial_\theta\log\mu_\theta(X_0)
 +\sum_{\text{jumps }t}\partial_\theta\log k_\theta(X_{t-},X_t)
 -\int_0^T\partial_\theta\lambda_\theta(X_t)\dd t.
\end{equation}
The waiting-time contribution cannot be discarded. RFQ deadline models are usually naturally discrete-event, so a Poisson likelihood should not be imposed merely because it is analytically convenient.

Trajectory-based response is discussed by \citet{maes2020}, with broader nonequilibrium background in \citet{maes2026}. Forward differentiation and time reversal have different support requirements. A one-way reset $q\to0$ may have no allowed reverse jump $0\to q$, making a reversed path ratio singular. We do not repair this by inventing reverse trades. An entropy-flux interpretation needs physical assumptions such as local detailed balance; exchange fees are not thermodynamic entropy production.

\subsubsection{Fixed-policy tangent recursion}
For a fixed baseline policy and smooth finite kernel,
\begin{align}\label{eq:tangent}
 V_k^b&=g_k^b+P_k^bV_{k+1}^b,\\
 \dot V_k^b&=\dot g_k^b+\dot P_k^bV_{k+1}^b+P_k^b\dot V_{k+1}^b.
\end{align}
A dot denotes a parameter derivative. Finite sums and the product rule prove the recursion. We check derivative row sums equal zero and include nonzero reward derivatives. An optimal value, however, is a maximum of branches. Even if both action values are smooth, $\max(\theta,-\theta)=|\theta|$ is not differentiable at zero. We differentiate a fixed baseline and compare discrete actions rather than differentiating the optimiser.

\subsubsection{Support, targets, cash paths, and ticks}
Four cases need separate treatment. At zero reset rate, trajectories containing resets are absent, so an ordinary positive-rate likelihood score cannot simply be evaluated at zero. A one-sided finite-matrix derivative may nevertheless exist. Changing a deterministic reset target can change path support. Changing deterministic cash updates can make complete cash-state path measures mutually singular. Finally, a quote rounded to a tick can cross an eligibility threshold through a finite jump even when its local derivative is zero.

A common primitive history with parameter-dependent payoff can resolve the deterministic cash-path issue when a regular primitive law is explicitly defined. A randomised mixture over a fixed finite set of tick-valid actions can define a smooth probability family. Neither construction automatically repairs an altered deterministic action map, an unsupported new market regime, or a large shock.

\subsection{Uncertainty bounds and guarded action selection}
Suppose every candidate baseline continuation estimate has a genuine simultaneous bound
\begin{equation}
 |\widehat Q_k^b(x,a)-Q_k^b(x,a)|\le\epsilon_k.
\end{equation}
Switching only when the estimated advantage over the baseline exceeds $2\epsilon_k$ ensures a positive true baseline-$Q$ advantage. Two candidate errors can each move the comparison by $\epsilon_k$, which explains the factor two. Repeating the rule at every state gives finite-horizon baseline nondecrease by backward induction. A fitted standard deviation, average calibration error, or chosen numerical margin is not that simultaneous bound.

A conservative model perturbation result illustrates the distinction. If two finite models share feasible actions, have one-step rewards bounded by $R$, terminal rewards bounded by $G$, uniform reward error $\epsilon_g$, terminal error $\epsilon_T$, and transition-row $\ell_1$ error $\delta_P$, then
\begin{equation}\label{eq:perturb}
 \norm{V_0-\widehat V_0}_\infty
 \le H\epsilon_g+\epsilon_T
 +\delta_P\left[\frac{RH(H-1)}2+HG\right].
\end{equation}
It applies to common fixed policies or optimal values of the two stated models. Its premises are uniform, not inferred from a low held-out mean error.

\subsubsection{A conditional finite-family Taylor envelope}
Fix a finite sufficient state, finite horizon, parameter-independent actions, and a baseline policy that does not change with $\theta$. On a closed interval assume twice continuously differentiable kernel $P_\theta$, expected reward $g_\theta$, and terminal reward $f_\theta$. Suppose actual uniform bounds are available:
\begin{equation}
 \norm{P'_\theta(x,\cdot)}_1\le L_1,\quad
 \norm{P''_\theta(x,\cdot)}_1\le L_2,\quad
 |g_\theta^{(j)}|\le R_j,\quad |f_\theta^{(j)}|\le G_j\quad(j=0,1,2).
\end{equation}
Define envelopes for $h$ remaining decisions by
\begin{align}\label{eq:envelopes}
 A_0&=G_0,&B_0&=G_1,&C_0&=G_2,\\
 A_h&=R_0+A_{h-1},\\
 B_h&=R_1+L_1A_{h-1}+B_{h-1},\\
 C_h&=R_2+L_2A_{h-1}+2L_1B_{h-1}+C_{h-1}.
\end{align}
Differentiating $V=g+PV_{\rm next}$ twice and using stochastic-row contraction proves $\|V\|_\infty\le A_h$, $\|V'\|_\infty\le B_h$, and $\|V''\|_\infty\le C_h$. The same envelopes hold for every candidate first action followed by the fixed baseline. Therefore, simultaneously over candidates,
\begin{equation}\label{eq:certificate}
 |Q_{\theta+\Delta}^b-Q_\theta^b-\Delta\partial_\theta Q_\theta^b|
 \le\frac12C_h\Delta^2.
\end{equation}
This supplies a response-truncation component of a two-error guard in a known finite family. It does not certify fitted transition, payoff, sampling, or numerical errors in the trading controller. The proof is in real arithmetic; ordinary numerical evaluation is not directed interval arithmetic. The supplement gives the full induction, analytic finite-family constants, and counterexamples.

\clearpage
\section{Full comparative design and statistical protocol}
\label{sec:full-protocol}
\subsection{Comparative estimand and inventory constraints}

Let $p$ denote a complete shared quote/hedge parameter package, $m$ the quote-price mode, and $L$ the exposure allocation. Let $\Pi_c(p,m,L;\omega,f)$ be raw terminal monetary PnL for controller $c\in\{\mathrm{B4},\mathrm{R2B}\}$ on primitive price/customer path $\omega$ with opponent family $f$. The contrast is
\begin{equation}\label{eq:estimand}
 \Delta(p,m,L)=\frac18\sum_{s=0}^7\E_{\omega\mid s}\left[
 \frac12\sum_{f=1}^2\{\Pi_{\mathrm{R2B}}(p,m,L;\omega,f)
                       -\Pi_{\mathrm{B4}}(p,m,L;\omega,f)\}\right].
\end{equation}
The two opponent repetitions are averaged within the same independent path. The primary fixes the B4-validation-selected package, quotes independent of own inventory, and the wider rectangle. Other packages, quote modes, and the tighter rectangle form descriptive secondary comparisons, preserving the primary estimand while revealing how the result varies across design choices.

For two unit-multiplier products define
\begin{equation}\label{eq:envelope}
 \mathcal C_L=\{q:|q_A|\le L,\ |q_B|\le L/2\}.
\end{equation}
The primary uses $L=20$ and the tighter comparison $L=10$. The public contract limits remain $|q_A|\le50$, $|q_B|\le25$. These private rectangles intersect the public limits before admission, actual target rounding, value evaluation, and future admissibility.

For $q\in\mathcal C_L$, $|q_A|+2|q_B|\le2L$. This gross A-equivalent loading proxy describes the inventory allocation. The rectangle is a strict subset of the corresponding gross-exposure ball and assigns capacity across products in advance. The experiment therefore holds admissible positions fixed and reports realised exposure and downside separately. The LAST\_PRICE scenario uses its specified settlement rule when computing final PnL.

\fig{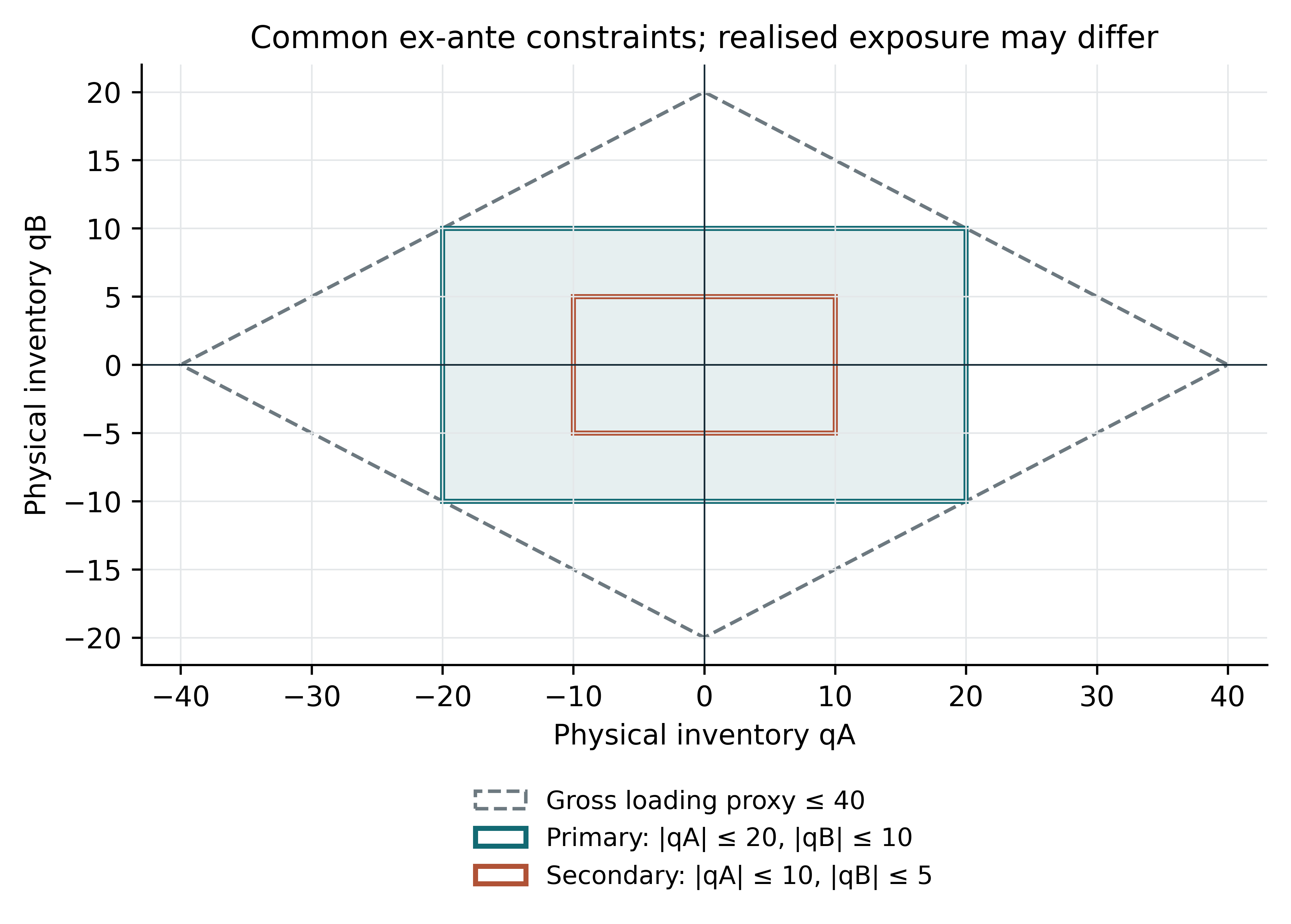}{0.86}{The two predeclared private inventory rectangles and the wider gross loading bound. Every point in the wider rectangle satisfies the gross bound. The rectangles set common ex-ante action constraints; realised exposure and downside are measured as policy outcomes.}

All possible live-quote fill subsets and pending execution outcomes must fit the private rectangle. A proposed hedge supplies capacity only after execution is confirmed. Realised customer fills are always booked in full, and any private-bound failure is recorded separately from cash accounting. Risk, participation, and downside are retained as outcomes across all sessions. The fixed rectangle makes admissibility directly checkable from the current inventory and reserved outcomes, without an additional remaining-budget state.

\subsection{Execution model and information parity}
The comparison uses the supplied offline execution engine's matching, fees, lot/tick rules, penalties, and terminal settlement. Both controllers apply the smaller private rectangles within the public contract limits. They share a reconciled batch boundary: resolve previous customer outcomes and actual inventory/cash, execute and confirm exchange actions, then recompute quotation capacity. Every realised customer fill is booked in full.

The primary quote-price rule evaluates the common edge/basis formula with its own-inventory term set to zero. Actual holdings continue to determine the cash ledger and admission. At the same public state, both controllers therefore calculate the same RFQ price. Their different positions can change which RFQs they admit, and all possible fill subsets enter capacity reservation.

The policies receive current public callback fields and their own outcomes. Hidden customer limits and competitors' full quotes remain within the simulator. R2B evaluates a specified future RFQ law, detailed in the supplement; the final benchmark compares B4 and R2B with response adaptation disabled.

\subsection{Equal prospective packages and validation}
Both controllers receive the same existing 24 distributed joint packages. The design crosses two controllers, two rectangles, and two quote modes. Each candidate has 12 training cases: four regular synthetic laws, three fresh paths per law, and alternating standard/wide development opponents. Total tuning effort is
\begin{equation}
 2\times2\times2\times24\times12=2{,}304\text{ policy executions}.
\end{equation}
The design gives both controllers the same candidate and evaluation counts. Computation times are recorded separately.

Within each rectangle/mode, each controller nominates its highest training-mean package, with the lowest fixed enumeration index breaking ties. Both controllers then evaluate both nominations on eight scenarios, twelve new paths per scenario, and both development opponents. This gives 3,072 validation executions on 96 independent price/customer paths. Repeated nominations retain their scheduled labels, while inference continues to use the independent path as its unit.

The common primary package is selected by B4's validation mean over those nominations. R2B's validation selection supplies the descriptive transfer comparisons. Packages, information, risk limits, and the primary contrast are fixed before final execution.

\subsection{Synthetic paths, held-out opponents, and coupling}
The eight equally weighted synthetic price families are four regular autoregressive basis laws, random-walk basis, alternating basis, regime/burst basis, and a martingale LAST\_PRICE settlement control. Their structures are fixed in advance, and each uses fresh primitive paths. LAST\_PRICE replaces the stipulated terminal-basis relation with last-price settlement, retaining customer edge and capacity opportunities. Separate no-customer-edge self-financing fixtures provide the martingale control checks.

Development opponents use the standard/wide laws. Two predeclared final opponent structures are held out from selection. One quotes tighter for larger RFQs; the other shifts its fair midpoint using current public basis. Both use public fields and event-keyed random streams. Their quote rules and parameters are fixed before final generation, and their exchange hedge actions are empty.

Factor, basis, customer, opponent, and tie primitives use disjoint phase/path/stream namespaces. A research RNG adapter keys the engine's uniform tie choice by RFQ identity, preserving the primitive tape across policies with different draw counts. Eligible-order and choice counts are checked. Each policy's eligible set determines its fills from those shared primitives. Dealers receive the public state and their own outcomes. Customer/public-price hashes are checked across every controller/package/rectangle/mode cell on a path.

\subsection{Planning, sealing, and independent units}
The validation primary pairs are averaged over the two opponent repeats. Let $\widehat\sigma_s^2$ be their within-scenario sample variance and define
\begin{equation}
 \widehat\sigma_{\rm eff}^2=\frac18\sum_{s=0}^7\widehat\sigma_s^2,\qquad
 N_{\rm req}=\left\lceil(1.960+0.842)^2\widehat\sigma_{\rm eff}^2/(2-1)^2\right\rceil.
\end{equation}
The calculation uses within-stratum variation. The planned count is rounded upward to a multiple of eight, floored at 1,024, and capped at 4,096 independent paths. Under the normal planning approximation, it targets 80\% power at a true gain of two against materiality one. We report both the required allocation and whether the cap binds.

Selected packages, sample size, executable/protocol/test sources, and execution-engine sources are sealed before final price generation. For $N$ final paths, the full comparison has
\begin{equation}
 2\text{ controllers}\times2\text{ package labels}\times2\text{ rectangles}
 \times2\text{ quote modes}\times2\text{ opponents}\times N=32N
\end{equation}
policy executions. The independent statistical unit is the price/customer path; replays, package labels, and controller counterfactuals are repeated measurements within the same $N$ paths.

\subsection{Inference and independent replay}
We use 5,000 bootstrap replicates, resampling paths within each of the eight fixed strata and averaging the two opponent repeats within each selected path. The sole primary is a two-sided 95\% interval for \cref{eq:estimand} at the frozen primary package/mode/rectangle.

A lower endpoint above $+1$ identifies a material R2B mean benefit in this mixture. An upper endpoint below $+1$ excludes that predeclared gain at the approximate interval level. Practical equivalence requires the complete interval to lie inside $(-1,+1)$, under the stated coverage assumptions. An upper endpoint below zero favours B4 in mean PnL. Secondary intervals, scenario summaries, and downside quantiles describe sensitivity around the primary result.

Every session's principal, customer signs, fees, penalties, inventory, and settlement is independently replayed. Exposure uses actual holdings at each price innovation. The audit also checks capacity envelopes, shared packages, and quote prices when both policies are live. A fixed prefix verifies sequential/parallel economic identity after removing wall-clock duration metadata. Any exception or unexplained accounting/constraint failure halts inference and preserves its complete fixture. All scheduled paths remain in the evidence record.

\input{historical_comparison}
\begingroup\raggedright\bibliographystyle{plainnat}\bibliography{references}\endgroup